\documentclass[letterpaper]{IEEEtran}
\usepackage{amsmath,amsfonts}
\usepackage{algorithmic}
\usepackage{algorithm}
\usepackage{array}
\usepackage{textcomp}
\usepackage{stfloats}
\usepackage{url}
\usepackage{verbatim}
\usepackage{graphicx}
\usepackage{cite}
\usepackage{subcaption}
\usepackage{makecell}
\usepackage{multirow}
\usepackage{microtype}
\usepackage{xspace}
\usepackage{xurl}
\usepackage[hidelinks,pdfusetitle]{hyperref}

\newcommand{\name}{SparsePIM+\xspace}
\newcommand{\email}[1]{\href{mailto:#1}{\nolinkurl{#1}}}

\title{SparsePIM+: Accelerating SpMV on HBM-based PIM via logic-die accumulators with opportunistic TSV utilization}
\author{Taewoon Kang, Namhun Kim, Geonwoo Choi, Taeweon Suh, Gunjae Koo\textsuperscript{*}\\[0.35em]
{\normalsize Department of Computer Science and Engineering, Korea University, Seoul, 02841, Republic of Korea}\thanks{\textsuperscript{*}Corresponding author.
E-mail addresses: \email{taewoon_kang@korea.ac.kr} (T. Kang),
\email{skagns3571@korea.ac.kr} (N. Kim),
\email{hnts03@korea.ac.kr} (G. Choi),
\email{suhtw@korea.ac.kr} (T. Suh),
\email{gunjaekoo@korea.ac.kr} (G. Koo).}}
\hypersetup{
  pdfauthor={Taewoon Kang, Namhun Kim, Geonwoo Choi, Taeweon Suh, Gunjae Koo},
  pdfkeywords={HBM-PIM, SpMV, Sparse matrix, Processing in memory, Logic-die accumulator}
}

\begin{document}

\pagestyle{plain}
\maketitle
\thispagestyle{plain}

\begin{abstract}

Sparse matrix–vector multiplication (SpMV) is a fundamental kernel in many applications, yet its performance is severely limited by irregular memory accesses and the accumulation of partial results on conventional architectures. While processing-in-memory (PIM) architectures mitigate data-movement overhead using high internal bandwidth, efficiently handling sparse data layouts and reducing partial results across distributed memory banks remain key challenges.

This paper proposes SparsePIM+, an HBM-based PIM architecture that accelerates SpMV through software–hardware co-design. SparsePIM+ introduces a software optimization that clusters matrix columns based on row-index similarity while balancing non-zero element distribution across bank groups to improve accumulation parallelism. It also employs a DRAM row-aligned sparse format (DRAF) that aligns sparse operands with DRAM row-buffer granularity to reduce indirect memory accesses and redundant data movement. On the hardware side, SparsePIM+ integrates bank-group accumulators (BGAs) for local accumulation within each bank group, where a bank group consists of four banks, and a logic-die global accumulator (GA) that aggregates partial results across bank groups via a lightweight arbitrator. The accumulated results are stored in an on-die buffer accessible by host memory controllers, enabling concurrent PIM execution and accumulation. 
Experimental results show that SparsePIM+ significantly improves accumulation efficiency and achieves an average speedup of 1.38$\times$ over prior HBM-based PIM designs for SpMV and 6.16$\times$ over an NVIDIA RTX 3080 GPU baseline, with a maximum speedup of up to 15.48$\times$.

\end{abstract}


\section{Introduction}\label{sec:intro}
Sparse matrix vector multiplication (SpMV) is a foundational kernel in scientific computing, graph analytics, circuit simulations, and machine learning workloads~\cite{PCG, CloudModeling, SCNN, PageRank, HITS, RWR, maringanti2009acceleration, circuit_simulation1, circuit_simulation2}. However, its performance is typically restricted by memory behavior rather than arithmetic computations since SpMV kernels generate highly irregular memory accesses, leading to poor compute-core utilization and inefficient use of the memory hierarchy. As a result, even highly optimized CPU/GPU implementations remain bottlenecked by off-chip bandwidth, access granularity, and index-driven accesses.

Processing-in-Memory (PIM) architectures, especially HBM-based PIM, have emerged as a promising approach that can mitigate data-movement costs in memory-intensive kernels by pushing compute cores closer to DRAM~\cite{kwon202125, lee2021hardware, kim2021aquabolt}. Prior studies demonstrate that in-memory accumulation and carefully orchestrated dataflows in HBM-based PIM can reduce data movement overhead and improve energy efficiency~\cite{kwon202125, lee2021hardware, kim2021aquabolt, kal2023aespa, baek2024psyncpim, SparsePIM}. 
In particular, SparsePIM~\cite{SparsePIM} introduced a DRAM row-aligned format (DRAF) together with bank-group accumulators (BGAs) to improve SpMV efficiency by reducing redundant row activations and enabling accumulation within each bank group (BG), where each BG consists of four banks.

Nevertheless, today's PIM approaches still face a fundamental scalability bottleneck when executing SpMV. Although BGAs can reduce partial results across banks within the same BG, the merged partial results must still be written back to the corresponding banks. These partial results are then fetched by the host memory controllers for global accumulation. 
Our analysis shows that this host-driven global accumulation incurs substantial data movement overhead, resulting in 1.56$\times$--11.81$\times$ higher data fetch time than in-memory computation, thereby inflating end-to-end latency and energy consumption.

The prior research for SpMV executions on HBM-based PIM addresses several performance hurdles of SpMV in-memory computations by aligning sparse data with DRAM row-buffer granularity and performing local accumulation within BGs to curtail redundant activations and bank conflicts~\cite{SparsePIM}. However, inter-BG accumulation remains an open problem that fundamentally limits performance and energy efficiency of SpMV on HBM-PIM, especially for matrices with heavy inter-bank row collisions. 
Another inefficiency arises from the fact that during PIM execution column commands do not utilize through-silicon vias (TSVs) for data movement. Instead, data transfers occur only between the DRAM subarray and the internal processing units. As a result, a substantial portion of TSV bandwidth remains idle throughout most PIM operations. Prior PIM architectures have not exploited these unused TSV cycles, leaving valuable vertical bandwidth underutilized during active computation.

This work builds upon SparsePIM~\cite{SparsePIM} by extending its architectural and execution model to address remaining scalability bottlenecks. The prior work demonstrates that employing a DRAM row-aligned format (DRAF) together with bank-group–level accumulation through bank-group accumulators (BGAs) effectively reduces redundant row activations and improves in-memory execution efficiency. However, overall performance remains constrained by inefficient inter-BG partial-result handling and the underutilization of vertical bandwidth. In order to further tackle the performance hurdles of SpMV computations in HBM-based PIM, we propose \name in this work. \name preserves the core design principles of the prior research, namely, row-buffer-aware data compression and near-bank parallel execution. 
\name augments this framework with new logic-die–level computation and execution-flow mechanisms. Specifically, by exploiting global accumulators on the logic die of an HBM stack and an opportunistic TSV-aware execution scheme, \name reduces the dominant data movement cost for inter-BG reduction and enables scalable SpMV execution across all banks without reintroducing read amplification.

We evaluate \name using a modified DRAMSim3~\cite{li2020dramsim3} simulator. Our evaluation results show that \name achieves up to 15.48$\times$ speedup compared to SpMV kernels using the cuSPARSE library on a GPU. In addition, the proposed DRAM row-based compression format reduces memory usage by up to 29.82\% compared to the conventional coordinate (COO) compression format. The computation engines in \name can efficiently parallelize the computations of non-zero elements with the proposed DRAM row-based data allocation format. We also estimate the power and area overhead of \name. The estimated dynamic power consumption of a single BGA is 31.85~$\mu W$, which meets the thermal design power (TDP) requirements of the existing HBM-PIM.

The key contributions of \name are summarized as follows:

\begin{itemize}
\item We propose global accumulators (GAs) for performing inter-BG reduction on the logic die of an HBM stack. Beyond BGAs working within BGs, GAs ingest partial sums from all banks and perform parallel reduction using a merge/buffer-tree organization. By aligning streams on row indices (index-sorted merging), GAs eliminate the dominant DRAM re-read path for inter-bank merges, substantially reducing partial-result read time and off-chip energy.

\item \name exploits underutilized TSVs for transferring partial results to GAs. Because PIM column commands do not occupy TSV resources, TSVs remain idle during subarray-level in-memory computation.
We propose leveraging the underutilized vertical bandwidth to opportunistically forward partial sums from banks to GAs without modifying HBM timing or command protocols. This mechanism converts idle TSV cycles into effective reduction bandwidth, mitigating global-merge stalls and improving inter-bank accumulation efficiency.

\item We propose software-assisted preprocessing and execution flow for \name. Host-side preprocessing converts inputs to a DRAF variant tailored for PIM execution (row-index alignment and column grouping). Execution proceeds with BGA-based and GA-based inter-BG merging running in parallel without requiring protocol changes or timing assumptions in HBM.
\end{itemize}

The remainder of this paper is organized as follows. 
Section~\ref{sec:background} reviews SpMV formats, the baseline HBM-based PIM architecture, and relevant background for SpMV execution on PIM systems. 
Section~\ref{sec:previous_work} discusses prior PIM-based approaches proposed for accelerating SpMV. 
Section~\ref{sec:motivation} analyzes the performance overhead of partial-result reduction and motivates the design of \name. 
Section~\ref{sec:proposed_architecture} presents the \name architecture and its execution flow. 
Section~\ref{sec:evaluation} describes the evaluation methodology and experimental results, including performance and hardware overhead analysis. 
Section~\ref{sec:related_work} reviews additional related work on PIM architectures and SpMV accelerators. 
Finally, Section~\ref{sec:conclusion} concludes the paper.

\section{Background}\label{sec:background}
\subsection{Sparse compression formats}\label{subsec:Compressed Format}
Sparse compression formats are widely adopted to reduce the storage overhead of datasets that contain a large proportion of zero-valued elements. However, while these formats significantly decrease memory footprint, they often introduce non-trivial performance challenges when deployed on parallel processing architectures. In large-scale workloads dominated by sparse matrix vector multiplication (SpMV), sparse matrices typically include vast numbers of zero entries, making na\"{\i}ve dense representations highly inefficient.

To avoid unnecessary storage and computation on zero values, sparse matrices are commonly represented by storing only non-zero elements along with their corresponding indices using compression formats. Among these, coordinate (COO), compressed sparse row (CSR), and compressed sparse column (CSC) formats are the most widely used in modern applications~\cite{saad2011numerical}. COO explicitly records two-dimensional coordinates for each non-zero element, whereas CSR and CSC employ pointer arrays to indicate the starting positions of non-zero elements along rows or columns, respectively.

Although these representations are storage-efficient, they fundamentally rely on indirect memory accesses driven by index lookups. As a result, processing units must fetch non-zero values together with their indices to perform SpMV computations. This access pattern leads to highly irregular memory behaviors, which severely limit effective utilization of both compute resources and memory bandwidth in conventional processors~\cite{kourtis2008optimizing, zhang2024near, yesil2020speeding}.

To mitigate these inefficiencies, prior studies have proposed alternative compression formats tailored to specific hardware targets, such as GPUs~\cite{CSPR2011, BRO_foramt, ashari2015model, maggioni2016optimization, gao2021amf} and domain-specific accelerators~\cite{DRF, malik2019sparse, pligouroudis2020modified, ReMCOO}. These approaches improve performance by reorganizing sparse data to enhance memory coalescing, reduce control divergence, or increase parallelism. Nevertheless, sparse compression formats that explicitly consider the architectural characteristics of PIM systems—particularly those based on two-dimensional DRAM cell arrays—remain relatively underexplored.

\subsection{SpMV computation methods}\label{subsec:outer product based SpMV}
\begin{figure}
    \centering
    \begin{subfigure}[b]{0.47\textwidth} 
        \centering
        \includegraphics[width=\textwidth]{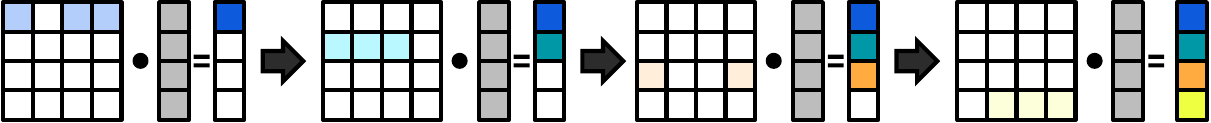}
        \caption{Inner product}
        \label{fig:innerprod}
    \end{subfigure}
    \hfill
    \begin{subfigure}[b]{0.47\textwidth}
        \centering
        \includegraphics[width=\textwidth]{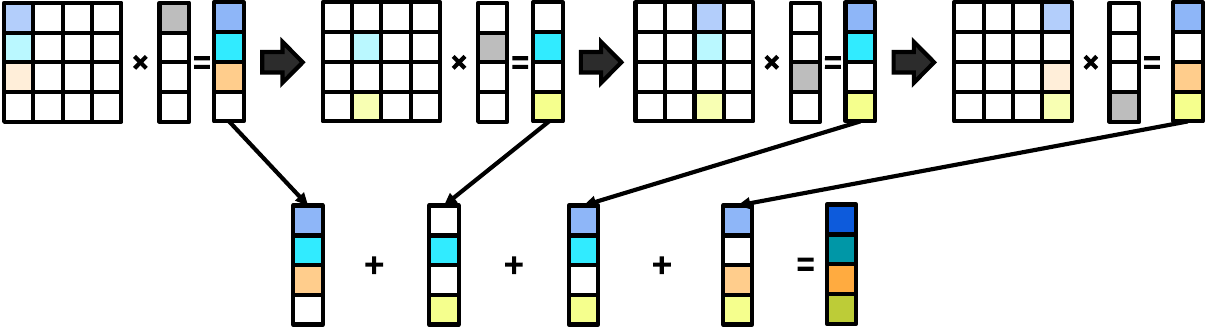}
        \caption{Outer product}
        \label{fig:outerprod}
    \end{subfigure}
    \caption{Comparison of SpMV computation}
    \vskip -5pt
    \label{fig:Outerproduct}
\end{figure}

SpMV can be implemented using two fundamentally different strategies: inner product and outer product, as illustrated in Fig.~\ref{fig:Outerproduct}. The inner product approach computes each output element as a dot product between a matrix row and the input vector. In this scheme, partial products generated from non-zero elements within a single row are accumulated to produce one element of the result vector, as shown in Fig.~\ref{fig:innerprod}.

For dense matrices, the inner product method can effectively exploit data-level parallelism and reuse input vector elements via local buffering. However, when applied to sparse matrices, this approach incurs substantial overhead due to index matching between sparse matrix entries and the input vector. Furthermore, because the number of non-zero elements (NZEs) varies across rows, the computational workload per output element becomes highly imbalanced. Such irregularity degrades performance on architectures that favor uniform and predictable execution patterns~\cite{chen2020tpspmv, niu2021tilespmv, giannoula2022sparsep}.

In contrast, the outer product approach decomposes SpMV into a sequence of vector–scalar multiplications between individual matrix columns and corresponding elements of the input vector, as shown in Fig.~\ref{fig:outerprod}. Each multiplication generates a partial result vector indexed by row positions, and the final output vector is obtained by accumulating these partial results across all columns. This approach avoids explicit index matching during multiplication, as each operation simply scales a sparse column by a scalar input value.

While the outer product method enables simpler multiplication logic and immediate generation of partial results, it introduces additional challenges related to intermediate storage. Specifically, partial results associated with the same row index must be accumulated across different columns, requiring extra buffering and accumulation mechanisms. Therefore, efficient dataflows and storage management strategies are essential to control the overhead of intermediate data in outer-product-based SpMV implementations~\cite{pal2018outerspace, kal2023aespa}.

\subsection{High bandwidth memory}\label{subsec:HBM}

\begin{figure}
    \centerline{\includegraphics[width=\columnwidth]{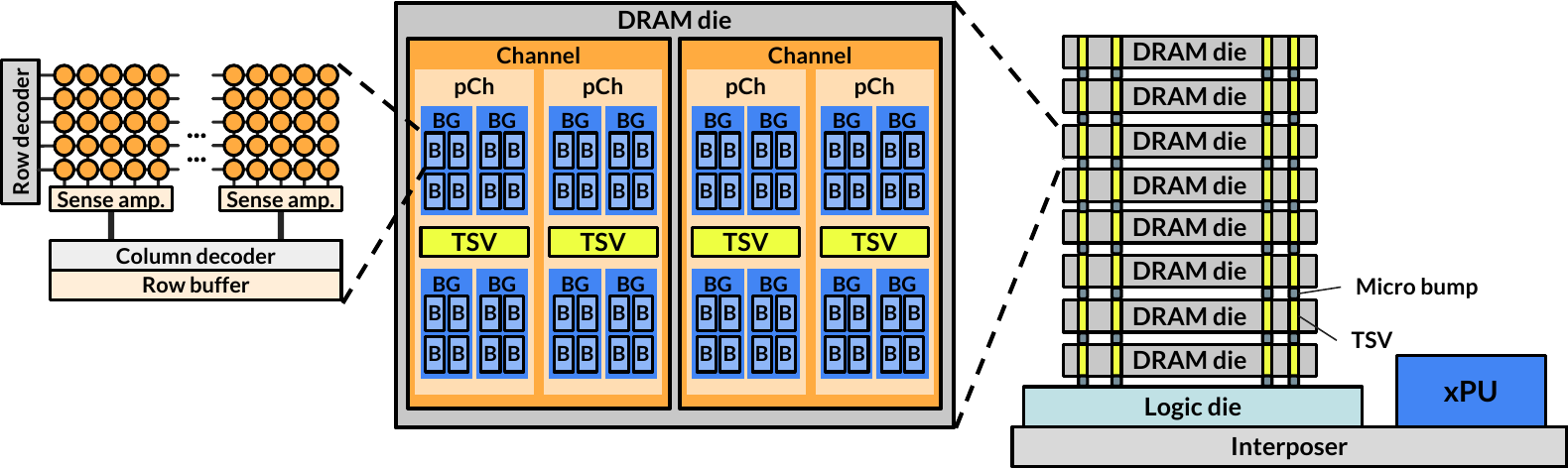}}
    \caption{HBM architecture and organization}
    \label{fig:HBM} 
\end{figure}

High bandwidth memory (HBM) is a three-dimensional stacked memory technology designed to provide substantially higher bandwidth and improved energy efficiency compared to conventional DRAM architectures~\cite{HBM_JEDEC, HBM2_JEDEC, jun2017hbm, lee201425, lee201618, cho20181, lee202022, park2022192, lee202413, sohn201618, oh202022, chae20234nm}. HBM achieves these benefits by vertically stacking multiple DRAM dies on top of a logic die and interconnecting them through TSVs, as illustrated in Fig.~\ref{fig:HBM}~\cite{5746413, jun2017hbm}. The logic die, also referred to as the base die, contains peripheral components such as data buffers, I/O circuitry, and physical interfaces (PHYs), and serves as the communication interface between the stacked memory dies and external processors via a silicon interposer. Each stacked memory die functions similarly to a conventional DRAM chip and contains arrays of DRAM cells organized into banks.

As shown on the left side of Fig.~\ref{fig:HBM}, an HBM stack is hierarchically organized into multiple channels, each supporting 128-bit-wide data transfers. To increase memory-level parallelism, each channel is further divided into two independent 64-bit pseudo-channels (pCh). While the two pChs share the same physical data bus, they maintain separate command and address interfaces. Each pCh contains multiple bank groups (BG), and each BG consists of several banks that operate independently. Within a bank, data cells are arranged into rows, which define the fundamental access granularity. During a read operation, a row is activated, and its contents are transferred into the row buffer via sense amplifiers. Column selection logic then extracts the requested data from the sense amplifiers. In HBM2, each row typically spans 1~KB of data~\cite{HBM2_JEDEC}, making row-level activation a critical factor in memory access efficiency.

\subsection{HBM-based PIM} \label{subsec:HBM-PIM based PIM Architecture}

\begin{figure}
    \centerline{\includegraphics[width=\columnwidth]{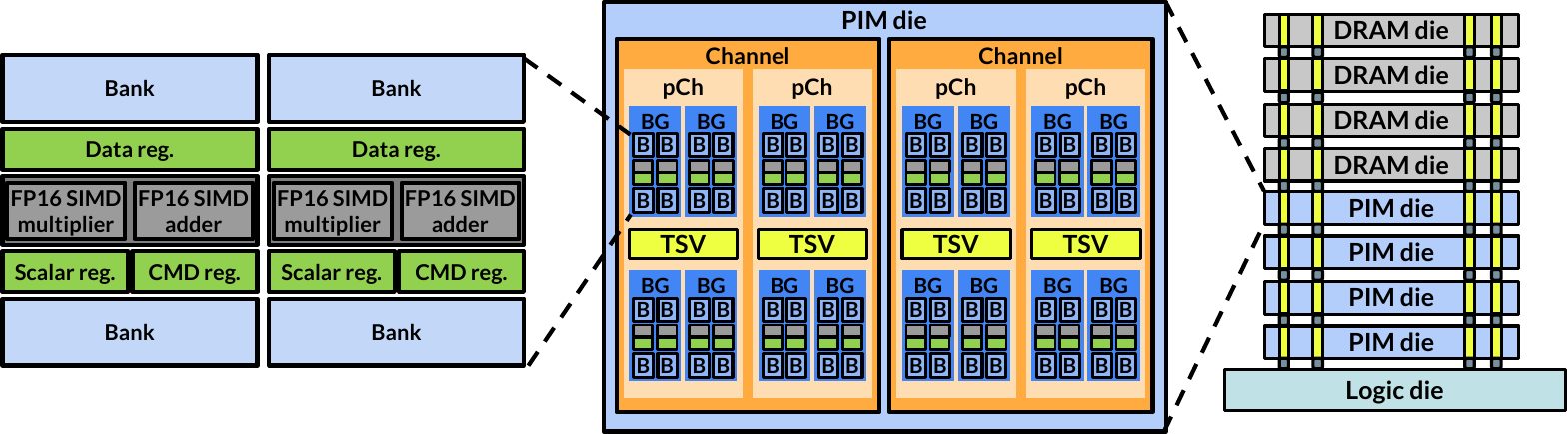}}
    \caption{HBM-PIM architecture}
    \label{fig:HBM-PIM} 
\end{figure}

Processing-in-memory (PIM) is an architectural paradigm that embeds computation capabilities directly within memory devices to alleviate the overhead associated with frequent data transfers between processors and memory. Recently, a commercial HBM-based PIM architecture, referred to as HBM-PIM (a.k.a., Aquabolt-XL~\cite{kim2021aquabolt}, FIMDRAM~\cite{kwon202125}), has been introduced~\cite{kwon202125, lee2021hardware, kim2021aquabolt}. As illustrated in Fig.~\ref{fig:HBM-PIM}, HBM-PIM integrates SIMD-style processing units and register files into the memory die itself.

To accommodate these processing elements, a portion of the DRAM rows within each bank is replaced by logic circuits on the PIM-enabled die. Consequently, the storage capacity of a PIM die is reduced compared to a conventional DRAM die. HBM-PIM operates in two modes: single-bank (SB) mode and all-bank (AB) mode. In SB mode, the HBM-PIM behaves similarly to standard DRAM, where commands target a specific bank for conventional read/write operations. In contrast, AB mode is designed to enable PIM execution by broadcasting memory commands to all banks simultaneously, effectively ignoring bank address fields. Under this mode, read and write commands—particularly column commands—are interpreted as triggers for PIM operations, causing the programmed PIM execution in command register files to be executed across all activated banks.

Once AB mode is enabled, PIM instructions are triggered by column commands and executed concurrently across banks. HBM-PIM provides a RISC-style instruction set that includes arithmetic, control, and data movement operations~\cite{lee2021hardware}. However, since the architecture is primarily optimized for dense matrix–vector workloads, it does not natively support indirect indexing operations, which are pervasive in sparse matrix processing.

\section{Previous Work}\label{sec:previous_work}
SpMV is a memory-intensive kernel due to its irregular memory access patterns originating from indirect indexing and sparse data structures. These characteristics often limit performance by generating a large number of fine-grained and uncoalesced memory transactions. To address this challenge, several studies have explored PIM-based approaches that accelerate SpMV by exploiting the high internal bandwidth and massive parallelism available within memory systems.

SpaceA proposes a PIM architecture for accelerating SpMV on hybrid memory cube (HMC)~\cite{SpaceA}. SpaceA integrates a two-level content-addressable memory (CAM) hierarchy to accelerate cache tag matching inside processing engines and applies software-level optimizations to distribute non-zero elements evenly across memory banks. In addition, SpaceA maps sparse matrix row data to physical memory rows to improve row-level data locality and leverages internal data movement capabilities supported by HMC. However, since HMC is not a standardized memory technology, the applicability of SpaceA is limited to specific memory configurations.

pSyncPIM is an HBM-based PIM approach designed to accelerate SpMV and sparse triangular solve (SpTRSV) workloads~\cite{baek2024psyncpim}. pSyncPIM introduces a partially synchronous execution model that enables semi-independent bank-level operations, reducing idle cycles caused by irregular computation patterns. While pSyncPIM effectively mitigates inefficiencies stemming from fully synchronous execution in HBM-PIM, it does not address the indexing overheads imposed by conventional sparse matrix compression formats.

SpDRAM~\cite{kang2024spdram} presents a DRAM-based SpMV acceleration framework that exploits in-DRAM bit-serial operations~\cite{seshadri2017ambit}. By leveraging bitwise computation primitives inside DRAM, SpDRAM performs arithmetic operations without transferring data to external compute units. SpDRAM also proposes a data allocation strategy tailored for bit-serial execution. Nevertheless, fully exploiting bit-serial computation requires complex bit-level control and orchestration mechanisms, which can introduce additional design complexity.

\section{Motivation}\label{sec:motivation}
\begin{figure}
    \centerline{\includegraphics[width=0.8\columnwidth]{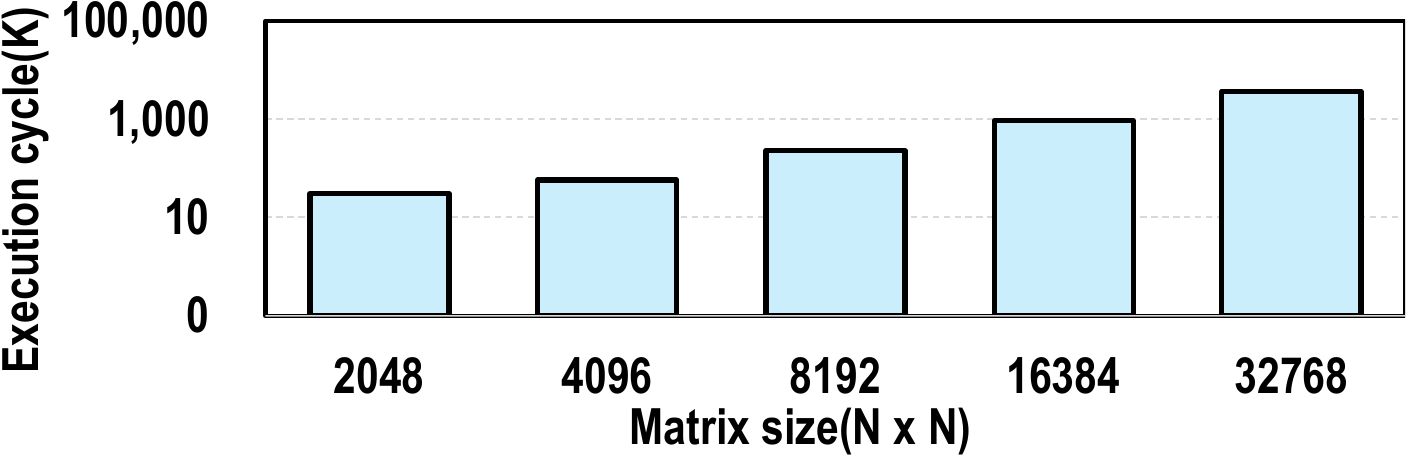}}
    \caption{Execution cycle of SpMV on HBM-PIM by the size of a sparse matrix}
    \label{fig:GEMV cycle} 
\end{figure}
The performance overhead of SpMV kernels becomes increasingly pronounced as modern applications adopt large-scale sparse data structures. To reduce the storage cost associated with a large number of zero-valued elements, SpMV kernels typically rely on compressed sparse matrix formats. However, as discussed in Section~\ref{subsec:Compressed Format}, compressed representations store index metadata together with NZEs, introducing indirect memory accesses during computation. Such indirect indexing significantly degrades efficiency in both processing units and memory systems~\cite{koo_iiswc15, SMASH}. In addition, NZEs are often distributed unevenly across rows or columns in sparse matrices, resulting in substantial load imbalance during parallel execution. This imbalance is particularly evident in graph analytics and neural network workloads, where sparse matrices frequently exhibit power-law distributions in the number of NZEs per row or column. In such cases, the overall execution time of SpMV is dominated by a small subset of rows or columns containing a large number of NZEs, leading to severe performance degradation when rows or columns are processed in parallel~\cite{INJE_ACCESS, POWER-LAW}.

Load imbalance poses an even greater challenge when SpMV kernels are executed on PIM-based architectures, where processing units are tightly coupled with individual banks or bank groups within a memory package. In these architectures, row or column data from large sparse matrices are distributed across multiple banks or bank groups, while inter-bank communication is typically limited. Consequently, non-uniform distributions of NZEs across banks lead to imbalanced workloads among bank-level processing engines, significantly reducing overall performance. To alleviate this issue, software-level optimizations are required to balance the distribution of NZEs across banks or bank groups associated with processing units. Such techniques aim to mitigate workload skew but cannot fully eliminate the fundamental challenges arising from irregular sparsity patterns.

\begin{figure}
    \centering
    \begin{subfigure}[b]{0.47\columnwidth} 
        \centering
        \includegraphics[width=\textwidth]{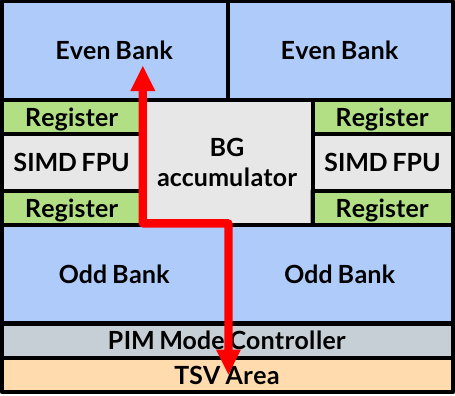}
        \caption{SB mode (DRAM mode)}
        \label{fig:DRAM_mode}
    \end{subfigure}
    \hfill
    \begin{subfigure}[b]{0.47\columnwidth}
        \centering
        \includegraphics[width=\textwidth]{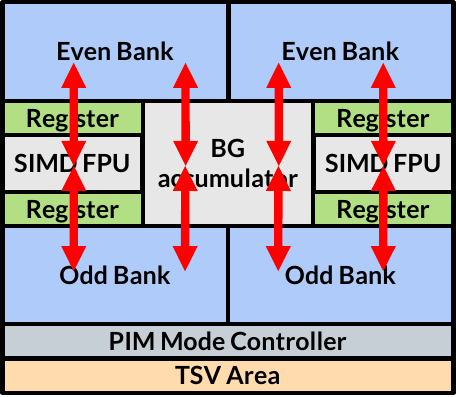}
        \caption{AB mode (PIM mode)}
        \label{fig:PIM_mode}
    \end{subfigure}
    \caption{Data movement paths in SB mode and AB mode}
    \vskip -5pt
    \label{fig:mode_comparison}
\end{figure}

To execute SpMV efficiently on PIM platforms, specialized architectural support is required to handle the irregular access patterns and sparsity inherent in sparse matrix computations. Nevertheless, existing PIM solutions such as HBM-PIM and GDDR6-AiM are primarily optimized for general matrix-vector operations rather than large-scale sparse workloads. To examine the performance implications of executing SpMV on such architectures, we evaluate the execution latency of SpMV kernels represented in a dense matrix format using a DRAMSim3-based HBM-PIM simulator~\cite{li2020dramsim3}, as illustrated in Fig.~\ref{fig:GEMV cycle}. Our results show that the execution cycles of SpMV increase rapidly with matrix size, indicating poor scalability. This analysis highlights that current HBM-PIM architectures exhibit significant inefficiencies when processing large-scale sparse matrices.

Another overlooked inefficiency in existing HBM-based PIM architectures lies in the underutilization of TSVs during PIM execution. In prior HBM-based PIM designs, including HBM-PIM, SparsePIM, and pSyncPIM, in-memory computation is performed using only the internal DRAM bandwidth between the row buffer and the near-bank processing units. During PIM execution, data does not traverse the TSV interface, and therefore, no off-die data movement occurs through the TSV links. Fig.~\ref{fig:mode_comparison} illustrates the data movement paths in SparsePIM under conventional DRAM mode and all-bank (AB) PIM mode. In DRAM mode, data flows vertically through the TSV area between DRAM dies and the logic die to serve host read/write requests. In contrast, under AB mode for PIM execution, arithmetic operations are performed within bank-local processing units, and data movement is confined to intra-bank and intra-BG paths. As a result, the TSV interface is not actively utilized during most PIM computation phases.

This lack of TSV utilization represents a missed opportunity for overlapping data reduction with computation. While bank-level SIMD units perform multiplications and local accumulation, the vertical bandwidth provided by TSVs remains unused. Consequently, inter-bank partial-result reduction must either wait for computation to complete or rely on additional DRAM read/write operations, increasing latency and energy overhead. This observation motivates the need for an architecture that can exploit otherwise idle TSV bandwidth during PIM execution.

\section{\name}\label{sec:proposed_architecture}

In this paper, we propose \emph{\name}, an HBM-based PIM architecture designed to execute large-scale SpMV efficiently. As discussed in Section~\ref{sec:motivation}, practical PIM execution of SpMV requires (i) software support to mitigate load imbalance across banks/bank groups and (ii) hardware support to reduce the overhead of sparse indexing and partial-result handling. \name follows the outer-product formulation of SpMV and combines three key components. First, \name applies a lightweight software preprocessing step to partition matrix columns such that NZEs are distributed evenly across bank groups while preserving row-index similarity within each group. Second, \name adopts a DRAM-aware compression format, \emph{DRAM row-aligned format (DRAF)}, which aligns sparse data layout with the DRAM row buffer to minimize inefficient indirect accesses. Third, \name provides in-memory partial-result accumulation using a two-level hierarchy: (i) \emph{bank-group accumulators (BGAs)} for intra-BG merging and (ii) a \emph{global accumulator (GA)} for inter-BG merging. A lightweight \emph{bank-side arbitrator} coordinates local transfers of partial results to GAs, enabling efficient reduction across bank groups without introducing a centralized controller.

\name performs SpMV operations using an outer-product approach, as described in Section~\ref{subsec:outer product based SpMV}. Execution follows the hierarchy of an HBM stack (see Section~\ref{subsec:HBM}). A SIMD floating-point unit (FPU) associated with two neighboring banks (i.e., even/odd banks within a bank group) computes vector-scalar multiplications using NZEs from a matrix column and a single input-vector element. Within each bank group, a BGA merges partial results produced by the banks within the group. To further reduce the performance overhead of reduction across multiple bank groups, \name forwards selected partial sums to GA through TSV links during available transfer windows to enable inter-BG accumulations.

\subsection{Software optimizations}\label{sec:sw_optimization}
\name executes vector-scalar multiplications for the outer-product SpMV using processing engines distributed across multiple banks. Hence, as described in Section~\ref{sec:motivation}, NZEs should be allocated evenly across banks or bank groups to avoid load imbalancing. In addition, \name benefits when NZEs that share the same row indices are placed within the same bank group, because intra-BG partial results can be merged locally by a local BGA. Accordingly, \name employs a software preprocessing step that jointly targets (i) load balancing across bank groups and (ii) increased row-index similarity within each group.

\begin{figure}
    \centerline{\includegraphics[width=\columnwidth]{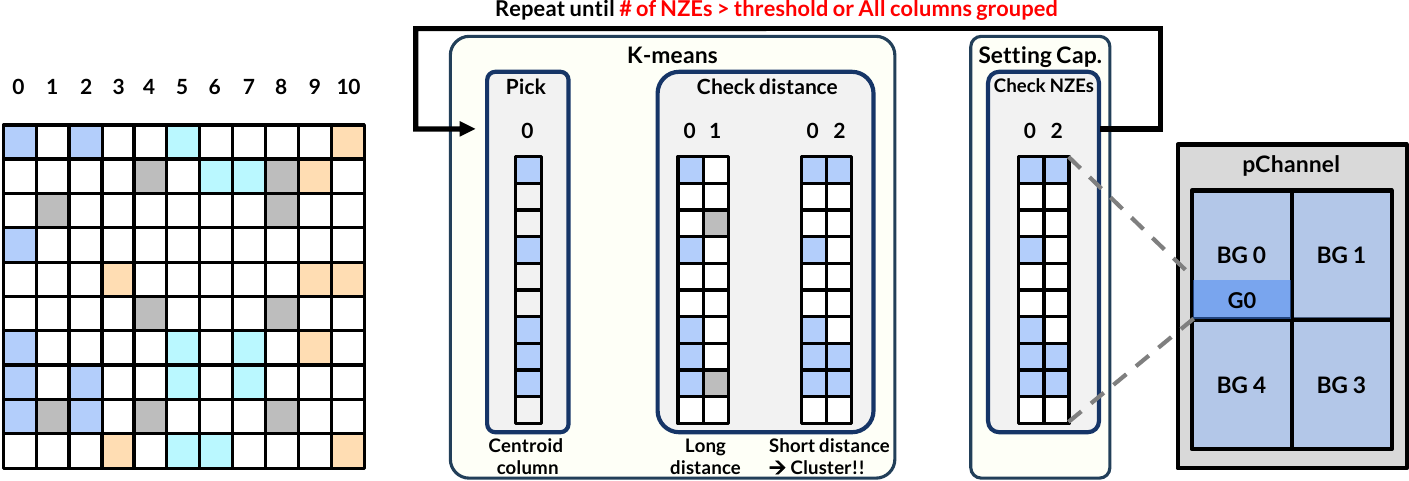}}
    \caption{Simplified execution flow of grouping columns based on row index similarity.}
    \label{fig:Grouping2}
\end{figure}

Fig.~\ref{fig:Grouping2} illustrates the column-grouping procedure using a $10\times10$ sparse matrix, where colored blocks represent NZEs. The preprocessing first selects a reference (centroid) column (e.g., \emph{column 0} in the figure). For each remaining column, it computes \emph{row-index similarity}, defined as the number of NZEs whose row indices overlap with those of the reference column. In the example, \emph{column 1} and \emph{column 2} have similarities of 1 and 3, respectively, with respect to \emph{column 0}. As a result, \emph{column 2} is grouped with the centroid column and assigned to the same bank group. Grouping columns with higher row-index similarity increases the likelihood that partial results generated by the outer-product computation share identical row indices, thereby improving the effectiveness of BGA accumulation.

We use K-means as the base clustering algorithm for sparse matrices~\cite{Kmeans} due to its relatively low preprocessing cost compared to more complex clustering methods~\cite{rodriguez2019clustering, wang2020efficiency, jain2010data}. Since \name uses a fixed number of bank groups for in-memory computations, the number of clusters is set to the number of bank groups on PIM dies. However, na\"{\i}ve K-means does not guarantee a balanced distribution of NZEs across clusters because columns can have highly varying numbers of NZEs. To address this limitation, \name applies a two-stage preprocessing flow consisting of \emph{bounded cap K-means} followed by a \emph{refinement} step.

\begin{algorithm}
\caption{Bounded cap K-means}
\label{algo:bounded_kmeans}
\begin{algorithmic}[1]
\item[] \textbf{Input:} col.nz[] (each c has nNZE(c), fmap(c)), k, maxIter, delta
\item[] \textbf{Output:} col.bg[] (initial assignment)

\STATE $totalN = \sum_{c} nNZE(c)$
\STATE $minCap = (totalN/k) \cdot (1 - delta)$
\STATE $maxCap = (totalN/k) \cdot (1 + delta)$

\STATE Initialize centroids[] $\leftarrow$ random columns

\FOR{each column \textbf{c} in col.nz[]}
    \FOR{each \textbf{bgIdx} $=0 \ldots k-1$}
        \IF{$nNZE(col.bg[\textbf{bgIdx}]) + nNZE(c) \leq maxCap$}
            \STATE $cost \leftarrow distance(fmap(c),\; centroids[\textbf{bgIdx}])$
            \IF{$nNZE(bg) < minCap$}
                \STATE $cost \leftarrow 0.5 \times cost$ (discount cost)
            \ENDIF
        \ENDIF
        \STATE assign \textbf{c} to the col.bg[\textbf{bgIdx}] with the smallest cost
    \ENDFOR
    \IF{no suitable cluster found}
        \STATE assign \textit{c} to the smallest $nNZE(col.bg[\textbf{bgIdx}])$
    \ENDIF
\ENDFOR

\STATE Update centroids (avg. each cluster's fmap(c))
\RETURN col.bg[]
\end{algorithmic}
\end{algorithm}

Algorithm~\ref{algo:bounded_kmeans} describes the first stage, \emph{bounded cap K-means}, of the software optimization. This algorithm extends standard K-means by explicitly constraining the number of NZEs assigned to each cluster using upper and lower bounds, defined by \emph{maxCap} and \emph{minCap}. During assignment, a column is considered for a cluster only if adding its NZEs does not exceed \emph{maxCap}. To prevent clusters from remaining underfilled, a cost discount is applied when the current NZE count of a cluster is below \emph{minCap}. This stage produces an initial assignment that balances row-index similarity and NZE distribution across bank groups.

\begin{algorithm}
\caption{Refinement}
\label{algo:refinement}
\begin{algorithmic}[1]
\item[] \textbf{Input:} col.bg[], col.nz[], refineIter, th
\item[] \textbf{Output:} col.bg[] (refined assignment)

\FOR{$iter = 1 \ldots refineIter$}
    \STATE Identify \textbf{``big cluster''} and \textbf{``small cluster''} in col.bg[]
    \FOR{each column \textbf{c}}
        \IF{moving \textbf{c} from \textbf{big cluster} to \textbf{small cluster} 
            \AND distance change $<$ th}
            \STATE Move \textbf{c} to \textbf{small cluster}
        \ENDIF
    \ENDFOR
    \IF{no improvement}
        \STATE \textbf{break}
    \ENDIF
\ENDFOR

\RETURN col.bg[]
\end{algorithmic}
\end{algorithm}

Algorithm~\ref{algo:refinement} presents the second stage, \emph{refinement}, which further improves load balancing across bank groups. While bounded-cap K-means enforces capacity constraints, residual imbalance may still remain due to the discrete nature of columns. The refinement step identifies a cluster with excessive NZEs (\emph{big cluster}) and a cluster with insufficient NZEs (\emph{small cluster}), and then attempts to migrate a column from the former to the latter. A migration is allowed only when the resulting increase in distance, reflecting loss of row-index similarity, is smaller than a predefined threshold \emph{th}. This process is repeated for a bounded number of iterations, yielding a final assignment that improves load balance while preserving row-index similarity.

We summarize the two steps of the software optimization as follows:

\textbf{Bounded cap K-means: }
The clustering objective is to group columns with high row-index similarity while keeping each cluster within the NZE capacity bounds. \name computes distances using feature maps and iteratively updates centroid columns. Unlike traditional K-means, bounded-cap K-means enforces NZE capacity constraints (\emph{minCap}, \emph{maxCap}) to prevent workload skew across bank groups. The process terminates when the maximum number of iterations is reached or when the centroids stabilize.

\textbf{Refinement: }
The refinement step further reduces residual imbalance across clusters. In each iteration, \name identifies a \emph{big cluster} (above-average NZEs) and a \emph{small cluster} (below-average NZEs), then attempts to move columns from the big to the small cluster if the similarity loss is within \emph{th}. The process continues until \emph{refineIter} is reached or no further improvements are observed.

We compare the complexity of our software optimization approach with SpaceA~\cite{SpaceA}.
SpaceA clusters rows to enable data reuse by organizing partitioned rows such that their internal NZEs share similar column indices, and its preprocessing includes assigning rows to logical PEs and mapping logical PEs to physical PEs. The first stage dominates its execution time, resulting in $O(N_{PE} \times N_{NZE} \times \log{N_{NZE}})$ complexity. In contrast, \name assigns columns during bounded-cap K-means by comparing \emph{n} data points (proportional to $N_{NZE}$), over \emph{k} clusters with average per-column NZE dimension \emph{d}, yielding $O(nkd)$ per iteration and $O(nkdt)$ for \emph{t} iterations. The refinement step evaluates clusters and potentially reassigns columns for \emph{r} iterations, resulting in $O(nr)$. Since \emph{t} and \emph{r} are typically much smaller than \emph{n}, the overall cost is dominated by $O(nkd)$. Depending on sparsity distributions (i.e., \emph{d} vs. $\log(N_{NZE})$), the two approaches can exhibit different preprocessing overhead trends.

\subsubsection{Parameter sensitivity}
We analyze the sensitivity of the preprocessing parameters, including the capacity slack parameter \emph{delta}, the number of K-means iterations, and the number of refinement iterations. The results reveal consistent trends across the evaluated workloads. Decreasing \emph{delta} tightens the NZE capacity bounds of clusters and generally improves load balance by reducing the standard deviation of NZEs across bank groups. In contrast, larger \emph{delta} values allow greater flexibility during clustering and tend to increase row-index similarity within clusters. The number of K-means iterations mainly affects clustering quality: increasing the iteration count slightly improves row-index similarity but provides limited benefit to load balance. On the other hand, the number of refinement iterations has the most direct impact on load balancing, as additional refinement steps progressively migrate columns from overloaded clusters to underutilized ones. Overall, these observations indicate that K-means iterations primarily control clustering quality, refinement iterations regulate the distribution of NZEs across clusters, and \emph{delta} acts as a tuning parameter that adjusts the trade-off between row-index similarity and load balance.

\subsection{DRAM row-aligned format}\label{subsec:draf}
\begin{figure}
    \centerline{\includegraphics[width=\columnwidth]{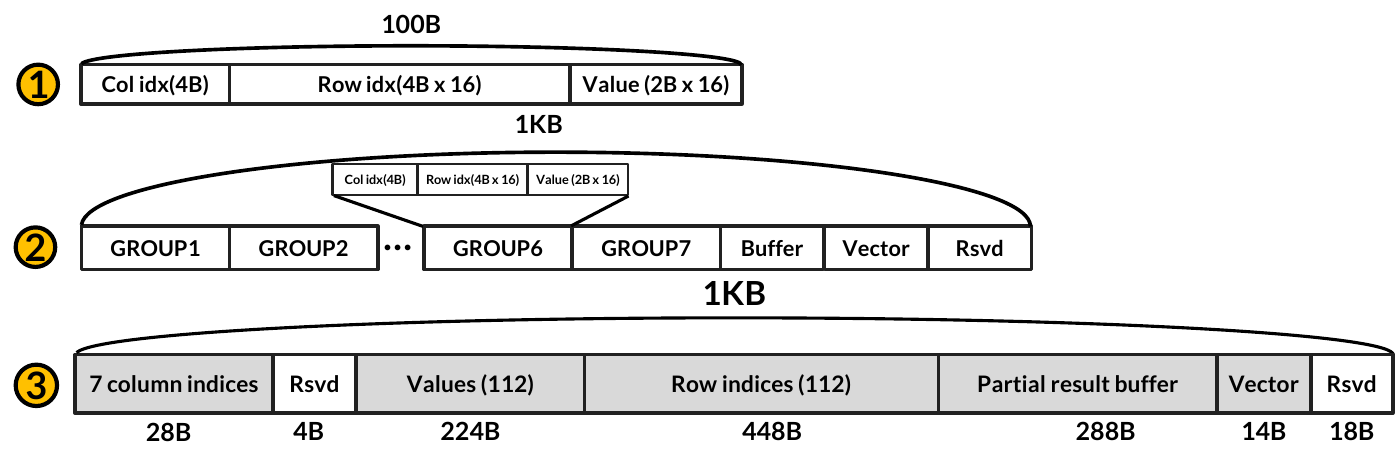}}
    \caption{DRAM row-aligned format for a DRAM row}
    \label{fig:DRAF}
\end{figure}

\name adopts a column-oriented sparse compression format aligned with DRAM row organization, referred to as DRAF (DRAM row-aligned format). Conventional sparse formats rely on index metadata to locate non-zero elements (NZEs), which introduces indirect memory accesses that are inefficient for DRAM’s two-dimensional cell organization. To reduce this overhead under an outer-product formulation, DRAF organizes column data and the required indices so that PIM operations can directly consume operands from the DRAM row buffer with minimal data movement.

Fig.~\ref{fig:DRAF} illustrates the construction and organization of DRAF within a DRAM row, where bracketed numbers indicate the number of elements stored in each field. We assume FP16 operands (2 bytes) for matrix and vector values and 4-byte entries for row and column indices. Since \name targets HBM2, DRAF is constructed to fit within a 1~KB DRAM page~\cite{HBM2_JEDEC}. The construction process begins by selecting a set of matrix columns assigned to the same bank group. For each selected column, non-zero elements are grouped in blocks of up to 16 values while preserving sorted row-index order, and the corresponding row indices are packed alongside the values.

As shown in the figure, DRAF packs multiple data fields into a fixed layout within a DRAM row, including column indices, NZE values, row indices, a partial result buffer, and the corresponding input vector elements. Under the assumed configuration, a single DRAM row can encapsulate up to seven groups of matrix columns, each group containing up to 16 NZEs, resulting in a maximum of 112 values and 112 row indices per DRAM row. If a column contains more than 16 NZEs, the remaining elements are placed into an additional column data group that reuses the same column index and follows the same packing procedure.

DRAF also reserves a dedicated field for storing partial results, referred to as the partial result buffer in Fig.~\ref{fig:DRAF} at the very bottom. Intermediate partial results generated during PIM execution are temporarily stored in the DRAM row buffer, eliminating the need for separate on-die storage. Because row indices for NZEs are already included in DRAF, no additional row-index metadata is required for partial results. Finally, the corresponding input vector elements are stored in the vector field. Since each DRAM row contains seven matrix columns, seven vector elements are stored accordingly. Reserved fields (Rsvd) are included to satisfy the 32-byte DRAM column access granularity. In particular, after packing the seven column indices and the corresponding vector elements, reserved space is inserted to align each logical field to a 32-byte boundary. By enforcing this 32B alignment, DRAF preserves the native DRAM column access granularity, enabling each column read to retrieve the required operands in a single DRAM access without additional column commands or misaligned fetch overhead.

An additional advantage of DRAF is that it enables efficient reuse of the sparse matrix layout across multiple SpMV executions. Once the DRAF-formatted rows are constructed and stored in memory, subsequent SpMV runs with a different input vector do not require reconstructing the sparse matrix data. The indices and NZE fields remain unchanged, and only the vector field needs to be updated. Specifically, by reading the column indices field and updating the corresponding vector elements in the vector field, \name can immediately initiate a new SpMV computation using the same DRAF layout. This design allows repeated SpMV operations to be executed efficiently without modifying the stored sparse matrix structure.

\subsection{Hardware architecture}\label{subsec:SparsePIM+_hw}
\begin{figure}
    \centerline{\includegraphics[width=\columnwidth]{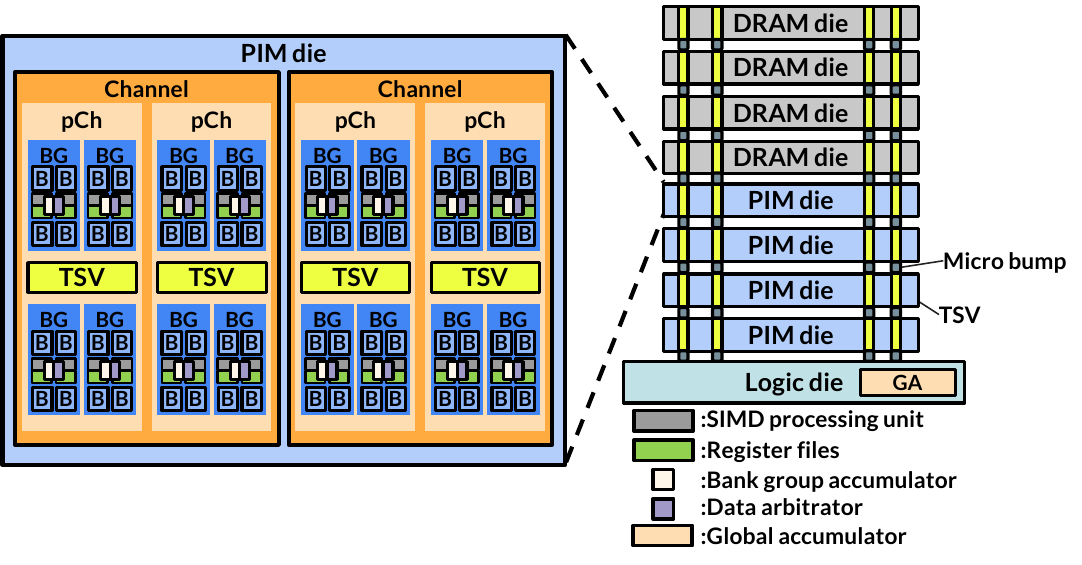}}
    \caption{Overview of proposed \name}
    \label{fig:architecture_overview}
\end{figure}

\name includes processing engines for vector-scalar multiplication and bank-group accumulator (BGA) for accumulation of partial results to support outer-product-based SpMV computation.  
Similar to existing HBM-PIM designs~\cite{kwon202125, lee2021hardware, kim2021aquabolt}, \name includes register files and a 16-lane SIMD FPU for FP16 arithmetic. The SIMD width matches the 32-byte DRAM column access granularity. As shown in Fig.~\ref{fig:architecture_overview}, a single SIMD FPU is associated with two banks (even/odd banks) within a bank group. \name stores microkernel-generated PIM instructions in command registers and triggers execution using standard DRAM commands to guarantee compatibility with conventional HBM command sequences.

\subsubsection{PIM instructions}\label{subsubsec:SparsePIM+_instruction}
\name adds two new PIM instructions, \emph{BMOV} and \emph{BACC}, building on the baseline HBM-PIM instruction set~\cite{lee2021hardware}.
Table~\ref{tab:BACC_BMOV} presents their formats and target components. \emph{BMOV} moves a selected element from the \emph{vector} field of the row buffer (Fig.~\ref{fig:DRAF}) into the scalar register to enable vector-scalar multiplications between a matrix column and a single input-vector element. \emph{BACC} initiates partial-result accumulation by transferring row indices (from the \emph{row indices} field in the row buffer) and corresponding partial results (from the data registers) into the BGA queues. Once the queues are populated, the BGA begins merging entries that share identical row indices.

\begin{figure}
    \centerline{\includegraphics[width=\columnwidth]{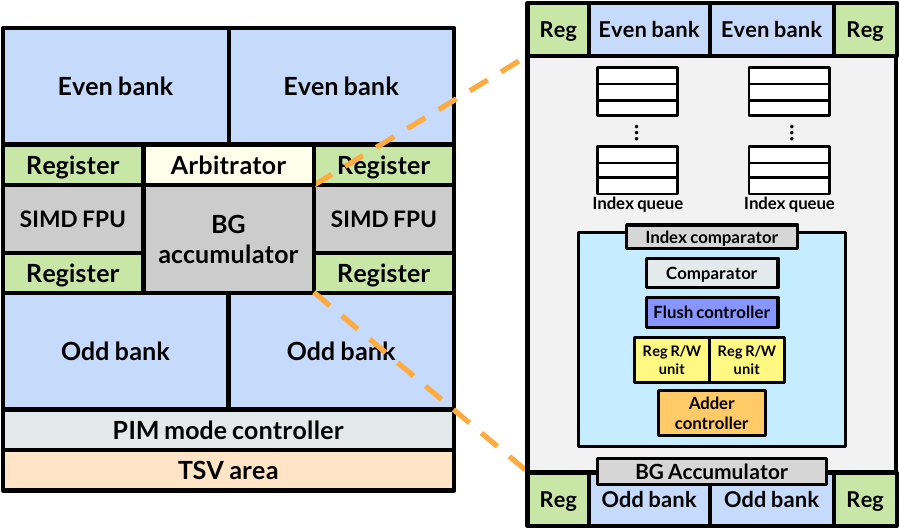}}
    \caption{Hardware architecture of processing units within a bank group}
    \label{fig:BG accumulator}
\end{figure}

\begin{table}
    \centering
    \caption{PIM instructions added in \name}
    \begin{subtable}[t]{\columnwidth}
        \centering
        \caption{SparsePIM instructions}
        \resizebox{0.84\columnwidth}{!}{
        \begin{tabular}{|c|c|c|c|}
            \hline
            Operation & Source A  & Source B & Destination \\
            \hline
            BACC & Row buffer & Data register & BGA \\
            BMOV & Row buffer & - & Scalar register \\
            \hline
        \end{tabular}
        }
        \label{tab:operations}
    \end{subtable}
    \begin{subtable}[t]{\columnwidth}
        \centering
        \vskip 9pt
        \caption{Instruction format}
        \resizebox{\columnwidth}{!}{
        \begin{tabular}{|c|c|c|c|c|c|c|c|c|c|c|c|c|c|c|c|c|c|c|c|c|c|c|c|}
            \hline
            & 31 & 30 & 29 & 28 & 27 & 26 & 25 & 24 & 23 & 22 & 21 & ... & 8 & 7 & 6 & 5 & 4 & 3 & 2 & 1 & 0 \\
            \hline
            \multirow{1}{*}{BACC} & \multicolumn{4}{c|}{OPCODE} & \multicolumn{3}{c|}{Unused} &
            \multicolumn{3}{c|}{SRC0} & \multicolumn{3}{c|}{Unused} &
            \multicolumn{4}{c|}{SRC0 Idx} & \multicolumn{4}{c|}{Unused}\\
            \hline
            \multirow{1}{*}{BMOV} & \multicolumn{4}{c|}{OPCODE} & \multicolumn{17}{c|}{Unused}\\
            \hline
        \end{tabular}
        }
        \label{tab:pim_hbm_format}
    \end{subtable}
    \label{tab:BACC_BMOV}
\end{table}

\subsubsection{Bank group accumulator (BGA)}\label{subsubsec:BG accumulator}
The right side of Fig.~\ref{fig:BG accumulator} depicts the hardware architecture of BGA. BGA aggregates partial results that share identical row indices within a bank group to reduce the number of partial results and improve write-back efficiency. Since the banks within the same bank group share a single BGA, partial results computed by those banks can be merged locally. In addition, each pseudo-channel (pCh) is equipped with a dedicated global accumulator (GA), resulting in a total of 16 GAs in an HBM stack. The software preprocessing in Section~\ref{sec:sw_optimization} increases the likelihood of row-index matches within a bank group, improving the BGA hit rate.

The BGA includes two index queues, where each entry contains a row index and its associated partial result. When executing \emph{BACC}, row indices from the \emph{row indices} field in the row buffer and partial results from the data registers are enqueued. Since a DRAM column access is 32 bytes, a single \emph{BACC} fills eight queue entries. In this paper, we set the depth of each index queue to 16, considering the power constraint of an HBM stack.

The BGA performs accumulation using an index comparator unit consisting of a comparator, a flush controller, register read/write units, and an adder controller. To merge partial results, the comparator inspects the head entries of the queues and compares their row indices~\cite{hegde2019extensor, sadi2019efficient, usui2016cost, mashimo2017cost}. If the indices match, the corresponding partial results are accumulated, one data register is updated with the merged value, and the other is cleared. If the indices differ, the entry with the smaller row index is dequeued. This process repeats until the queues are empty. To preserve sorted ordering and prevent queue overflow, the flush controller clears the queues when necessary (e.g., when a \emph{BACC} arrives while a queue exceeds a validity threshold). The adder controller leverages otherwise-idle SIMD adders during outer-product execution by routing accumulation operands through the SIMD addition datapath.

\subsubsection{Global accumulator (GA)}\label{subsubsec:GA}
\begin{figure}
    \centerline{\includegraphics[width=\columnwidth]{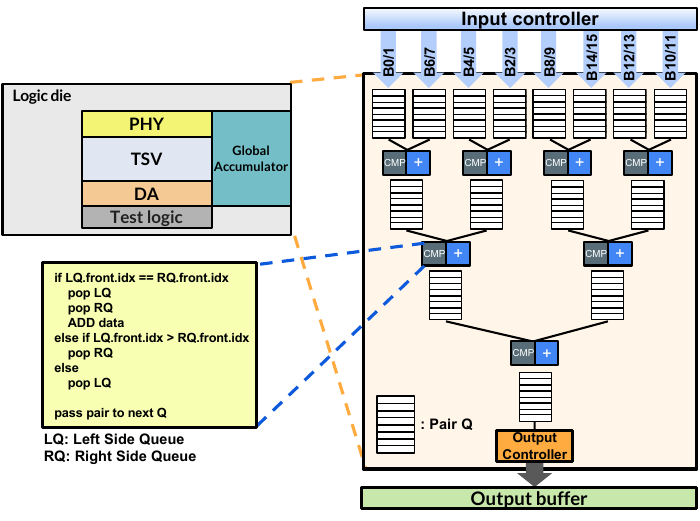}}
    \caption{Global accumulator}
    \label{fig:GA}
\end{figure}

While BGAs reduce partial-result traffic within each bank group, their accumulation scope is limited to intra-BG partial results. In large sparse matrices, partial results often span multiple bank groups, requiring additional reduction steps beyond bank-group boundaries. To address this limitation, \name employs a \emph{global accumulator (GA)} located in the logic die, as illustrated in Fig.~\ref{fig:GA}. GA performs inter-BG accumulation by collecting partial sums generated by multiple BGAs and merging them according to their row indices using a merge-based accumulation structure.

As shown in Fig.~\ref{fig:GA}, partial results forwarded from different bank groups enter the GA through TSV interfaces and are processed by a hierarchical comparison-and-accumulation pipeline. The GA compares row indices of incoming partial sums and incrementally merges matching entries while propagating unmatched entries to subsequent stages. To minimize interference with ongoing bank-level computation, \name schedules partial-result transfers to the GA by exploiting available TSV transfer windows. This design improves TSV utilization and enables efficient inter-BG accumulation without stalling bank-local SpMV computations.

\subsubsection{Bank-side arbitrator}\label{subsubsec:arbitrator}
\name also places a lightweight \emph{bank-side arbitrator} adjacent to each bank group to coordinate partial-result forwarding to the GA. The arbitrator serializes competing local requests (e.g., BGA-to-GA transfers vs. other bank-group activities that share the same interface resources) and ensures conflict-free partial-result transfers. Unlike centralized controllers, the arbitrator operates locally with minimal control state, preserving a simple execution model while enabling efficient inter-BG accumulation.

\subsection{Execution flow}\label{sec:Execution Flow}

\begin{figure}
    \centerline{\includegraphics[width=\columnwidth]{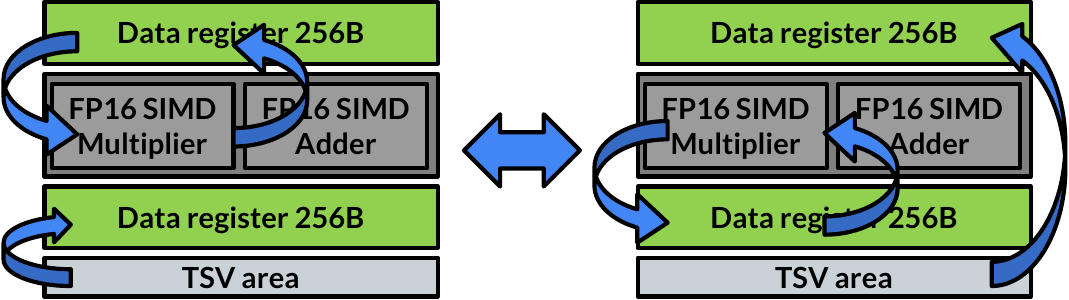}}
    \caption{Data register double buffering scheme}
    \label{fig:tsv_scheme}
\end{figure}

We now describe the overall execution flow of \name. Initially, an HBM stack operates in single-bank (SB) mode to function as a conventional memory device. \name first applies software preprocessing to (i) partition matrix columns into bank groups and (ii) balance the NZE distribution across bank groups, as described in Section~\ref{sec:sw_optimization}. Next, \name compresses the sparse matrix and the input vector using the DRAF format (Section~\ref{subsec:draf}) and stores the formatted data into target bank groups in the HBM stack.

To perform PIM operations, \name switches the HBM stack to all-bank (AB) mode. It then programs the compiled PIM instructions into the command registers of the bank groups and triggers execution using standard DRAM commands. Before computation, the DRAM rows formatted in DRAF are activated (via ACT commands) so that the row-buffer contents, including column indices, non-zero elements, row indices, and vector elements, become accessible to the in-memory processing units. Because AB mode synchronizes bank-group operations, PIM instructions across the stack proceed in lockstep while leveraging bank-level parallelism.

\name performs outer-product vector-scalar multiplication as follows. Using \emph{BMOV}, a bank loads one element from the \emph{vector} field in the row buffer into the scalar register. Then, the SIMD multipliers compute vector-scalar products between the scalar and the NZEs in the \emph{NZEs} field, producing 16 partial results that are stored in data registers.

Next, \name initiates intra-BG accumulation via \emph{BACC}. Row index values in the \emph{row indices} field are transferred to the BGA queues together with the corresponding partial results from the data registers. The BGA merges partial results that share identical row indices and writes merged values back to the data registers to reduce the number of partial results produced within the bank group.

After intra-BG accumulation, \name manages the movement of partial results using a double-buffered data register organization, as illustrated in Fig.~\ref{fig:tsv_scheme}. Each bank group maintains two data registers that alternate their roles between computation and data transfer. While one data register is actively used as the operand storage for SIMD execution, the other data register temporarily holds previously computed partial results and streams them through the TSV interface. Once the TSV transfer completes, the roles of the two data registers are swapped. This ping-pong switching enables continuous SIMD execution while overlapping TSV data movement, effectively hiding TSV transfer latency.

To further perform reduction across multiple bank groups, \name forwards selected partial sums to the GA for inter-BG accumulation. Specifically, the arbitrator grants TSV access in a round-robin manner across banks within a pseudo-channel, sequentially allowing Bank 0 (bank0 in BG0) through Bank 15 (bank3 in BG3) to transmit partial sums from their bank-side registers to the GA. This scheduling ensures fair and orderly utilization of TSV bandwidth while preventing contention among banks. The transfer is synchronized with the DRAM read command, such that partial sums are forwarded during column read operations without introducing additional command overhead. The GA merges incoming partial sums by row index and stores the accumulated results in an on-die \emph{output buffer} located in the logic die alongside the GA. Since the output buffer is directly accessible by the host, the host can retrieve the accumulated results while PIM execution continues. This design enables overlap between in-memory computation (i.e., multiplication and local accumulation) and accumulation of the remaining partial sums (i.e., global accumulation) to effectively reduce end-to-end execution latency.

\name repeats the vector-scalar multiplication and accumulation flow for the column groups encapsulated in each DRAF row (up to seven columns per DRAM row under the assumed configuration). This hierarchical reduction (i.e., BGA for intra-BG merging and GA for inter-BG merging) significantly cuts down the volume of partial results transferred across the memory hierarchy. By overlapping SIMD computation, TSV transfers, and host-side consumption of GA outputs, \name further improves overall execution efficiency while maintaining compatibility with the HBM command protocol.

\section{Evaluation}\label{sec:evaluation}

\begin{table}
\centering
\caption{Configurations of SparsePIM+ and baseline}
\resizebox{0.8\columnwidth}{!}{
\begin{tabular}{l|c}
\hline
\textbf{Component} & \textbf{Configuration} \\
\hline
\hline
\multicolumn{2}{c}{\textbf{SparsePIM+}} \\
\hline
\hline
No. of SIMD FPU / BG & 2 \\
No. of BGA / BG & 1 \\
No. of total GA & 16 \\
\hline
Memory type & HBM2 \\
No. of pCh & 16 \\
No. of BG / pCh & 4 \\
No. of banks / BG & 4 \\
No. of rows & 16,384 \\
No. of columns & 32 \\
Total capacity & 6GB \\
Clock frequency & 1 GHz \\
Timing parameters & { $t_{CCDS} = 1$, $t_{CCDL} = 2$, $t_{RAS} = 34$,}\\
& { $t_{RP} = 14$, $t_{RCDRD/WR} = 14$,}\\ 
& { $t_{RRDS} = 4$, $t_{RRDL} = 6$, $t_{RL} = 14$} \\
\hline
\multicolumn{2}{c}{\textbf{Baseline (NVIDIA RTX 3080)}} \\
\hline
\hline
No. of CUDA cores & 8,704 \\
Clock frequency & 1,440 MHz / 1,710 MHz \\
Memory bandwidth & 760.3 GB/s (peak bandwidth) \\
Device memory & 10GB GDDR6X \\
\hline
\end{tabular}
}
\label{tab:system_specifications}
\end{table}

In order to evaluate \name, we use a cycle-accurate simulator derived from DRAMSim3~\cite{li2020dramsim3}. The detailed system configuration is listed in Table~\ref{tab:system_specifications}. To remain consistent with the thermal design power (TDP) and logic-area assumptions adopted in prior HBM-PIM designs~\cite{kwon202125, lee2021hardware, kim2021aquabolt}, processing logic is integrated into only four dies, while the remaining four dies operate without logic circuits. Namely, we assume that the HBM-based PIM for \name includes four PIM dies out of eight dies of an HBM stack. The simulator is extended to precisely account for execution cycles consumed by both memory commands and in-memory computation.

To evaluate SpMV performance, we implement a micro-kernel in assembly using the custom instruction set described in Section~\ref{subsubsec:SparsePIM+_instruction}. The kernel is loaded into the command register via memory write commands, allowing the simulator to faithfully model instruction fetch and execution behavior. As each vector–scalar multiplication generates 16 partial results per \emph{MUL} instruction, the kernel issues two consecutive \emph{BACC} instructions, each accumulating eight row indices of matrix from the DRAM row buffer.

For comparison, we evaluate SpMV execution on NVIDIA RTX 3080 GPU using cuSPARSE~\cite{cusparse}. We chose RTX 3080 to ensure direct comparability with the prior study, pSyncPIM~\cite{baek2024psyncpim}, which adopts the same GPU platform. The specification of the RTX 3080 is also listed in Table~\ref{tab:system_specifications}. GPU execution time is measured using \emph{cudaEvent}, capturing the elapsed time from host-to-device data transfer through kernel execution to host-side result retrieval. Each experiment is repeated five times on a real system, and the reported performance corresponds to the average execution time to mitigate run-to-run variability. For \name, we measure the end-to-end execution time of an SpMV kernel, including kernel programming, PIM initialization, in-memory computations, and result retrieval at the host.

To estimate the area cost and power consumption of \name, we implement the processing units and buffers of \name in SystemVerilog. We synthesize the RTL model of \name using Synopsys Design Compiler.
Although modern DRAM processes such as 1ynm, 1znm, and 1anm employ sub-14~nm technology~\cite{dram_process, tang2021pitch}, we adopt the SAED 14~nm FinFET process for hardware evaluation to ensure consistency with prior PIM studies and to provide a conservative estimation of area and power overheads.

\subsection{Workload}\label{subsec:Sparse suite}
\begin{table}[t]
\centering
\caption{Sparse matrix workloads}
\resizebox{\columnwidth}{!}{\begin{tabular}{c l l c c}
\hline
ID & Workload & Domain & Size & Ratio of NZEs \\
\hline
w1  & rma10             & CFD  & 46,835    & 1.082E--03 \\
w2  & pdb1HYS           & CB   & 36,417    & 1.652E--03 \\
w3  & crankseg\_2       & SE   & 63,838    & 1.744E--03 \\
w4  & pwtk              & SE   & 217,918   & 1.248E--04 \\
w5  & xenon2            & MS   & 157,464   & 1.559E--04 \\
w6  & shipsec1          & SE   & 140,874   & 2.004E--04 \\
w7  & lhr71             & Chem & 70,304    & 3.092E--04 \\
w8  & ohne2             & SDS  & 181,343   & 3.364E--04 \\
w9  & consph            & SE   & 83,334    & 4.387E--04 \\
w10 & ct20stif          & SE   & 52,329    & 5.023E--04 \\
w11 & bcsstk32          & SE   & 44,609    & 5.174E--04 \\
w12 & cant              & SE   & 62,451    & 5.218E--04 \\
w13 & Stanford          & WGA  & 281,903   & 2.910E--05 \\
w14 & soc-sign-epinions & SNA  & 131,828   & 4.841E--05 \\
w15 & webbase-1M        & WGA  & 1,000,005 & 3.106E--06 \\
\hline
\end{tabular}
}
\label{tab:sparse_matrix_suite}
\end{table}

Table~\ref{tab:sparse_matrix_suite} lists the sparse matrix datasets used in our evaluation. Each matrix is characterized by its application domain, matrix dimension (size), and the ratio of non-zero elements (ratio of NZEs), defined as the number of non-zero elements divided by the total number of matrix elements. For brevity, application domains are abbreviated as follows: SE for structural engineering, Chem for chemical process simulation, WGA for web graph analysis, CB for computational biology, SNA for social network analysis, CFD for computational fluid dynamics, SDS for semiconductor device simulation, and MS for material science. Using the datasets, we evaluate the performance of the proposed architecture and analyze the impact of software preprocessing and the DRAF compression format on SpMV execution.

\name primarily targets workloads with a low ratio of non-zero elements (NZEs), where the proposed sparse-aware data layout and accumulation mechanisms can effectively reduce indirect accesses and improve computational efficiency. In such workloads, sparse matrices contain a large number of zero elements, and organizing only the NZEs in a DRAM-aware format allows the architecture to exploit row-buffer locality while reducing irregular memory accesses.

When the ratio of NZEs in a matrix becomes relatively high (i.e., the matrix is relatively dense), the benefit of sparse compression becomes limited because the overhead of storing indices and managing sparse structures can outweigh the reduction in memory footprint. In such cases, the matrix can be processed using the conventional dense matrix-vector multiplication (GEMV) execution model supported by existing HBM-PIM architectures. Specifically, the matrix can be stored in a dense layout and executed using the baseline PIM instructions without relying on the DRAF representation. This design allows \name to remain compatible with existing HBM-PIM execution models while focusing on accelerating workloads with a low ratio of NZEs.

\begin{table}
\centering
\caption{Effective bytes per non-zero element (NZE) of sparse compression formats}
\resizebox{\columnwidth}{!}{\begin{tabular}{lcccc}
\hline
Workload & NNZ & COO & CSR/CSC & DRAF \\
\hline
w1  & 2,374,001  & 10.00 & 6.08 & 7.38  \\
w2  & 2,190,591  & 10.00 & 6.07 & 7.39  \\
w3  & 7,106,348  & 10.00 & 6.04 & 7.02  \\
w4  & 5,926,171  & 10.00 & 6.15 & 7.79  \\
w5  & 3,866,688  & 10.00 & 6.16 & 8.12  \\
w6  & 3,977,139  & 10.00 & 6.14 & 8.13  \\
w7  & 1,528,092  & 10.00 & 6.18 & 10.62 \\
w8  & 11,063,545 & 10.00 & 6.07 & 7.59  \\
w9  & 3,046,907  & 10.00 & 6.11 & 7.97  \\
w10 & 1,375,396  & 10.00 & 6.15 & 8.36  \\
w11 & 1,029,655  & 10.00 & 6.17 & 8.54  \\
w12 & 2,034,917  & 10.00 & 6.12 & 8.30  \\
w13 & 2,312,497  & 10.00 & 6.49 & 15.31 \\
w14 & 841,372    & 10.00 & 6.63 & 15.00 \\
w15 & 3,105,536  & 10.00 & 7.29 & 37.23 \\
\hline
\end{tabular}
}
\label{tab:bytes_per_nze}
\end{table}

In order to further quantify the compression efficiency of each compression data format, we compute the \emph{effective bytes per NZE} as shown in Table~\ref{tab:bytes_per_nze}. We compare the effective bytes/NZE for COO, CSR/CSC, and DRAF. For the COO compression format, each NZE stores a 4-byte row index, a 4-byte column index, and a 2-byte FP16 data, resulting in 10 bytes/NZE. The CSR/CSC formats store a single row/column index for NZEs that share the same row/column, thus the effective bytes/NZE of CSR/CSC is obviously lower compared to COO. For DRAF, we compute effective bytes/NZE using the memory footprint excluding the partial-result buffer and vector fields, while still including row-aligned \emph{unused} space. Note that DRAF stores the fixed number (i.e. 112) of elements as explained in Section~\ref{subsec:draf}. Across the evaluated workloads, CSR/CSC exhibits 6.04--7.29 bytes/NZE, while DRAF requires 7.02--37.23 bytes/NZE.

For extremely sparse workloads, DRAF exhibits high effective bytes/NZE since many columns cannot fully utilize DRAF's packing granularity (i.e. the reserved space for NZEs per column). In particular, DRAF requires 15.31 bytes/NZE for Stanford, 15.00 bytes/NZE for soc-sign-epinions, and 37.23 bytes/NZE for webbase-1M. These results reveal that DRAF does not always minimize storage footprint for extremely sparse matrices. However, DRAF provides DRAM-row-aligned and direct accesses for PIM operations instead of irregular index-driven indirect accesses created by the existing sparse compression formats. Consequently, DRAF trades the efficiency of data accesses and PIM operations with the storage efficiency of the existing index-based sparse compression formats.

\subsection{Performance} \label{subsec:Performance}

\begin{figure}
\begin{subfigure}{\columnwidth}
    \centerline{\includegraphics[width=\columnwidth]{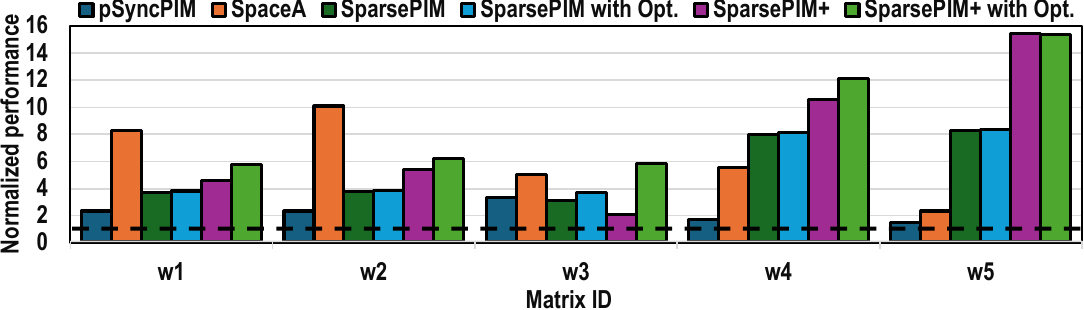}}
    \caption{Low sparsity workloads (w1-w5)}
\end{subfigure}

\begin{subfigure}{\columnwidth}
    \centerline{\includegraphics[width=\columnwidth]{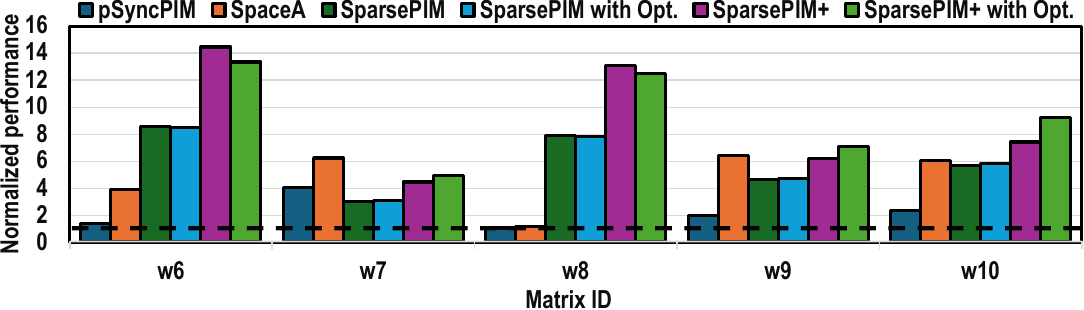}}
    \caption{Medium sparsity workloads (w6-w10)}
\end{subfigure}

\begin{subfigure}{\columnwidth}
    \centerline{\includegraphics[width=\columnwidth]{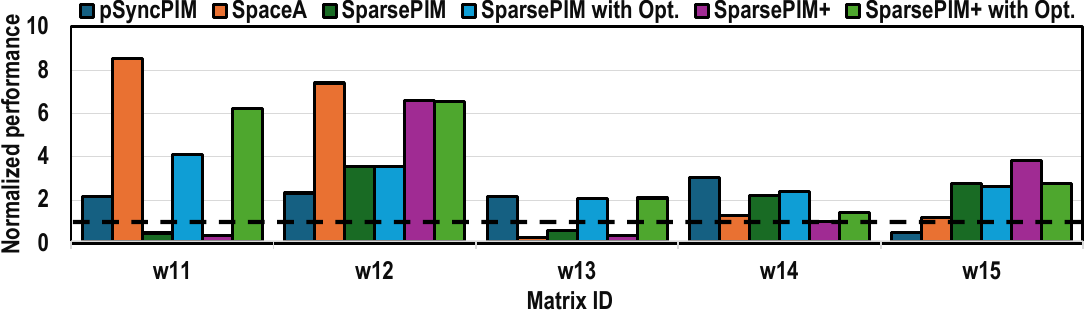}}
    \caption{High sparsity workloads (w11-w15)}
\end{subfigure}

\begin{subfigure}{\columnwidth}
    \centerline{\includegraphics[width=\columnwidth]{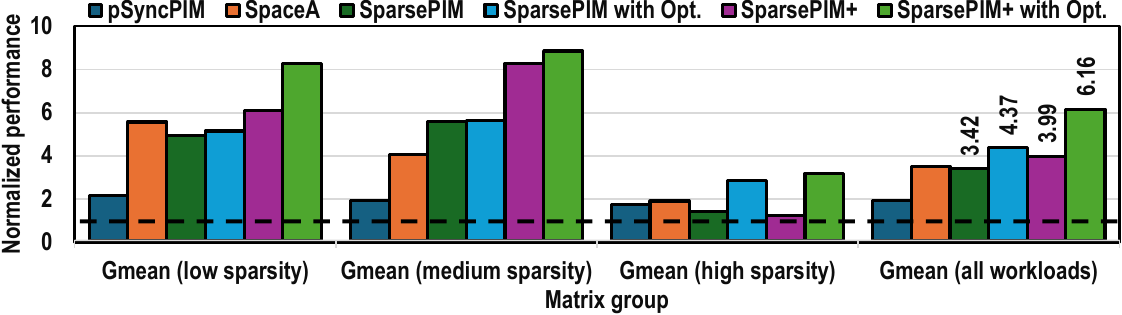}}
    \caption{Geometric mean performance}
\end{subfigure}
\caption{Performance comparison (categorized by the ratio of NZEs).}
\label{fig:performance}
\end{figure}

Fig.~\ref{fig:performance} presents the performance of the evaluated systems, normalized to the GPU baseline implemented using cuSPARSE on an NVIDIA RTX 3080. Figs.~\ref{fig:performance}(a)–(c) report normalized performance for matrices categorized by the ratio of NZEs (low, medium, and high sparsity groups), while Fig.~\ref{fig:performance}(d) summarizes the geometric mean across the groups.
We compare \name with two prior studies, SpaceA and pSyncPIM. SpaceA accelerates SpMV kernels using an HMC-based PIM architecture with a two-level CAM hierarchy~\cite{SpaceA}. pSyncPIM is an HBM-based PIM solution that reduces idle cycles of irregular operations through a partially synchronous execution model~\cite{baek2024psyncpim}. SparsePIM is our previously proposed HBM-based PIM architecture for SpMV acceleration~\cite{SparsePIM}. SparsePIM with Opt. combines SparsePIM with the software optimizations described in Section~\ref{sec:sw_optimization}. \name further integrates the global accumulators into SparsePIM as described in Section~\ref{subsubsec:GA}, and the label \emph{with Opt.} indicates the software optimizations are applied. 

Across the evaluated workloads, the proposed \name consistently improves performance over prior PIM-based designs. In particular, incorporating inter-bank-group accumulation significantly enhances execution efficiency by reducing redundant partial-result handling. When software optimization is enabled, the extension achieves the highest overall performance, demonstrating a geometric mean speedup of 6.16$\times$ over the GPU baseline, with a maximum speedup of up to 15.48$\times$ across the evaluated workloads. This improvement indicates that hierarchical accumulation combined with optimized data placement effectively mitigates the memory and synchronization overheads inherent in large-scale SpMV execution.

Workloads with highly skewed sparsity patterns exhibit distinct performance trends. For matrices with extremely low non-zero ratios, such as w13, w14, and w15, the benefits of aggressive in-memory accumulation are limited by sparse column structures. In these cases, a large fraction of columns contains only a small number of non-zero elements, increasing the amount of zero padding required by DRAF. As a result, the relative impact of padded computation and memory accesses becomes more pronounced, reducing the achievable speedup despite improved row-index similarity and balanced clustering. Moreover, under such sparse conditions, the accumulation overhead in GAs increases due to the reduced effectiveness of partial-result consolidation, further limiting performance gains. In particular, for w14, this additional accumulation burden outweighs the benefits of hierarchical accumulation, leading to a slight performance degradation compared to SparsePIM.

Although the performance benefit becomes smaller for extremely sparse workloads, \name still exhibits the performance uplifts over the GPU baseline for these workloads. The benefit is not determined by the ratio of NZEs alone, but also by the absolute number of NZEs, the column-wise distribution of NZEs, and row-index overlap. For example, webbase-1M has an NZE ratio of only 3.106$\times$10$^{-6}$, but still contains approximately 3.11 million NZEs. However, when many columns contain only one or two NZEs, DRAF rows become underutilized and the relative cost of padded operations increases. Therefore, \name remains beneficial when the reduction in irregular accesses and partial-result movement outweighs DRAF padding overhead, but its advantage becomes limited for matrices with extremely low column occupancy and low row-index overlap.

For workloads with moderate to high overlap in row indices across columns, the proposed extension delivers significant gains. By enabling inter-BG accumulation, partial results are merged in an HBM stack during the execution pipeline. This effect is particularly evident in large matrices with power-law degree distributions, where a significant fraction of partial sums span multiple bank groups. The extended architecture with GAs can perform reduction across bank groups efficiently to curtail both memory traffic and synchronization overhead.

For workloads w11 and w13, enabling software optimization leads to a clear performance improvement over the unoptimized configuration. This gain is primarily attributed to more efficient column placement during the construction of DRAF, which reduces unnecessary memory consumption. Because the degree of zero padding in DRAF is sensitive to how matrix columns are grouped, optimized column assignment lowers the amount of padded data within DRAM rows. Consequently, both the effective memory footprint and the number of DRAM accesses are reduced, resulting in improved execution efficiency.

Overall, the results demonstrate that performance is primarily governed by the interaction between sparse matrix structure and accumulation locality. By combining software-based clustering with hierarchical accumulation across bank groups and the logic die, the proposed extension improves execution efficiency across a wide range of sparsity patterns while preserving compatibility with existing HBM-based PIM execution models.

We also compare \name with the prior PIM-based solutions for SpMV kernels. Our evaluation results exhibit that \name outperforms the prior PIM architectures for the majority of the evaluated workloads. Compared to pSyncPIM, which primarily focuses on mitigating synchronization overhead among banks, \name reduces execution overhead by aggressively eliminating partial results through hierarchical accumulation, yielding clear performance advantages for matrices with significant inter-BG overlap. SpaceA proposes a SpMV acceleration solution based on HMC by exploiting near-memory processing and internal memory-level parallelism. In contrast, the proposed \name consistently achieves higher execution efficiency across diverse workloads by aligning sparse data with DRAM row access granularity and minimizing redundant data movement. As a result, the proposed \name outperforms prior PIM-based designs in most cases, demonstrating that the hierarchical reduction of partial results in \name is a particularly effective approach for accelerating SpMV on HBM-based PIM architectures.

These results also indicate that the dominant bottleneck differs between conventional processors and SparsePIM+. On conventional processors, the performance of SpMV operations is mainly limited by irregular memory accesses caused by index-based sparse compression formats. Such accesses reduce cache efficiency and make it difficult to fully utilize the available external memory bandwidth. In contrast, SparsePIM+ alleviates this bottleneck by using the DRAM-friendly compression format to provide DRAM-row-aligned operands that can be directly accessed by the PE datapath. Therefore, matrix values, row indices, and vector elements are accessed from the activated row buffer without additional pointer chasing or scattered memory lookups. Moreover, multiplication and local accumulation are performed inside the HBM stack using internal DRAM bandwidth, while the GA exploits otherwise idle TSV cycles during AB-mode PIM execution for inter-BG reduction. As a result, SparsePIM+ is not primarily limited by external memory bandwidth or host-side irregular access latency. Instead, after irregular accesses are removed, the remaining overhead is mainly determined by PIM-side computation, DRAF-induced padded operations, and BGA/GA accumulation. This effect is more evident in extremely sparse workloads, where underutilized DRAF rows increase the relative cost of padded operations and limit the accumulation opportunities across bank groups.

\subsection{Impact of global accumulators}

\begin{figure}
    \centerline{\includegraphics[width=\columnwidth]{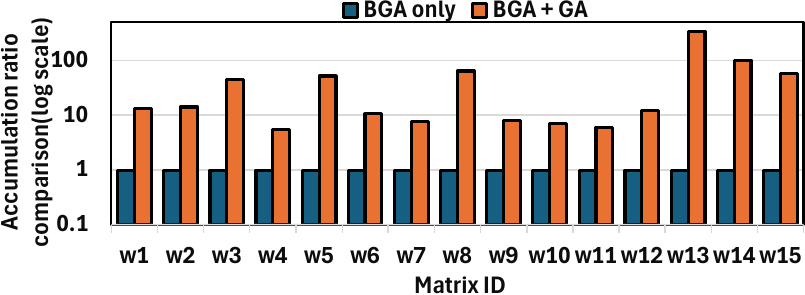}}
    \caption{Accumulation ratio comparison}
    \label{fig:accumulation_ratio} 
\end{figure}

To evaluate the effectiveness of the proposed global accumulators (GAs), we compare accumulation behavior between a baseline configuration that employs only bank-group accumulators (BGA-only) and the proposed configuration that integrates both BGAs and GAs (BGA+GA). We use the \emph{accumulation ratio}, defined as the reduction factor of partial results achieved through in-memory accumulation, normalized to the BGA-only case.

Fig.~\ref{fig:accumulation_ratio} presents the accumulation ratios across the evaluated workloads on a logarithmic scale. With only BGAs enabled, accumulation is limited to intra-BG partial results. On the other hand, when GA-based inter-BG accumulation is enabled, the accumulation ratio increases significantly, ranging from several times to more than two orders of magnitude, depending on the workload. 

To evaluate the effectiveness of GA in reducing host-side accumulation overhead, we analyze the normalized host accumulation burden derived from the accumulation-ratio results. Compared to the BGA-only baseline, the proposed GA reduces the host accumulation burden by 93.13\% on average across 15 workloads, leaving only 6.87\% of the original host-side reduction work. This reduction ranges from 84.43\% to 99.70\%, depending on the degree of inter-BG row-index overlap. These results show that GA effectively absorbs inter-BG partial-result reduction within the HBM stack, thereby alleviating host-side data movement and accumulation overhead.

In the BGA-only design, all remaining partial results need to be written back to DRAM banks and retrieved by the host after PIM executions are complete. In contrast, with GA enabled, partial results accumulated across bank groups are forwarded to the GA located at the logic die and stored in on-die output buffers. The host can access this buffer while PIM execution is still in progress, allowing host-side accumulation of the remaining partial sums to overlap with in-memory computation.

Furthermore, because the host retrieves results directly from the output buffers associated with each pCh in the GA, the access latency is comparable to a DRAM row-hit–like access rather than a full DRAM read that may incur row-miss or refresh delays. In addition, since many partial sums have already been accumulated within the GA, the host only needs to process a significantly smaller amount of data. These characteristics allow the host to benefit from both lower access latency and reduced partial sum work compared to retrieving all partial results from DRAM banks.

As a result, GA not only reduces the volume of partial results transferred from DRAM banks but also shortens the critical path of SpMV execution by enabling concurrent PIM-side and host-side accumulation. This cooperative accumulation model is particularly effective for workloads with high inter-BG overlap in row indices, as reflected by the large accumulation ratios observed in Fig.~\ref{fig:accumulation_ratio}, which reports accumulation ratios measured with software optimization enabled.

\subsection{Evaluation of software optimization}\label{subsec:SW Optimization}

\begin{figure*}
    \centerline{\includegraphics[width=\textwidth]{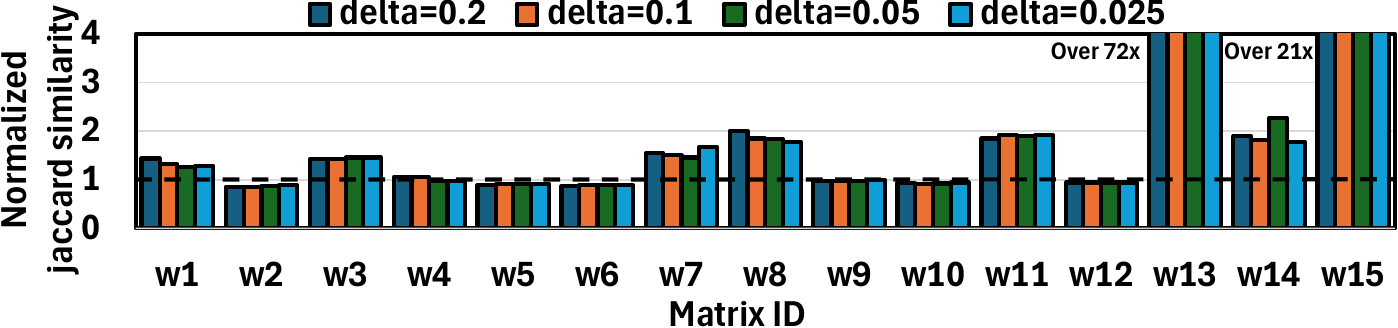}}
    \caption{Jaccard similarity}
    \label{fig:jaccard_similarity} 
\end{figure*}

\begin{figure*}
    \centerline{\includegraphics[width=\textwidth]{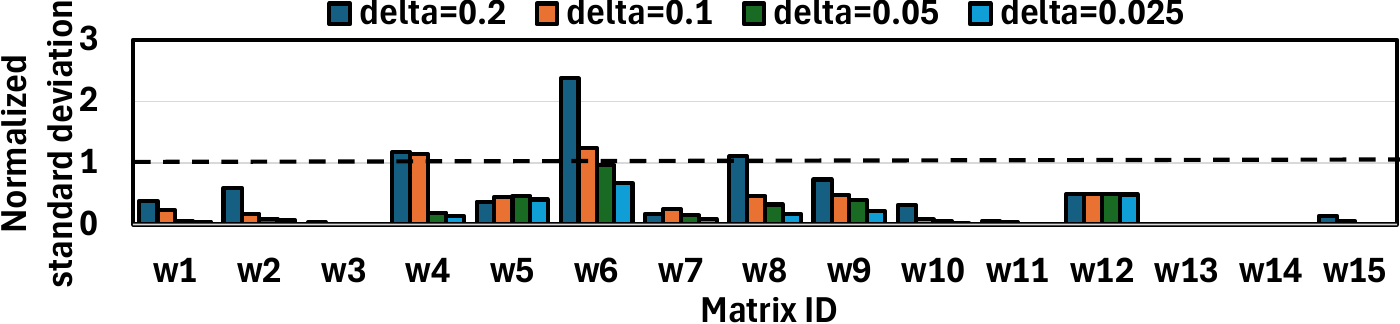}}
    \caption{Standard deviation}
    \label{fig:standard_deviation} 
\end{figure*}

\subsubsection{Row index similarity}~\label{sec:jaccard_similarity}

We evaluate the effectiveness of the software optimization described in Section~\ref{sec:sw_optimization} in increasing row-index similarity among clustered matrix columns. As a baseline, we consider a naive clustering strategy that partitions the sparse matrix into \emph{K} clusters by sequentially grouping columns such that each cluster contains the same number of columns. This approach is similar to the one-dimensional column partitioning scheme used in the prior work~\cite{giannoula2022sparsep}.

Due to the architectural characteristics of \name, higher overlap in row indices among non-zero elements processed within the same bank-group accumulator (BGA) improves accumulation parallelism and overall efficiency. To quantitatively analyze this effect, we measure row-index similarity using the Jaccard similarity metric. Given two columns $A$ and $B$, the Jaccard similarity is defined as $J(A,B) = \frac{|A \cap B|}{|A \cup B|}$, where $A$ and $B$ denote the sets of row indices corresponding to non-zero elements in each column.

For each cluster, we compute the Jaccard similarity across all possible column pairs and take the average value. The final Jaccard similarity score is obtained by averaging these per-cluster values across all clusters. Fig.~\ref{fig:jaccard_similarity} reports the Jaccard similarity after software optimization, normalized to the baseline clustering scheme.

Based on preliminary exploration, the hyperparameters \emph{maxIter}, \emph{refineIter}, and \emph{threshold} are set to 30, 5, and 0.2, respectively. We vary the \emph{delta} parameter, which controls the allowable imbalance in non-zero element distribution, and evaluate its impact on row-index similarity.

Across nearly all workloads and \emph{delta} values, the optimized clustering consistently achieves higher row-index similarity than the baseline. In particular, workloads w13 and w5 show up to $72\times$ and $21\times$ increases in Jaccard similarity, respectively. These results indicate that the proposed clustering strategy effectively groups columns with highly overlapping row indices, enabling BGAs to merge partial results more efficiently and improving accumulation throughput.

\subsubsection{Load imbalance}~\label{sec:load_imbalance}

The proposed software optimization also targets the imbalance in the distribution of non-zero elements across clusters. To quantify this effect, we measure the standard deviation of the number of non-zero elements per cluster. A smaller standard deviation indicates a more uniform distribution and, consequently, better load balance among bank groups.

Fig.~\ref{fig:standard_deviation} presents the normalized standard deviation results with the \emph{Refinement} phase enabled. When the hyperparameter \emph{delta} is set below 0.05, the normalized standard deviation remains below 1 for all evaluated workloads, indicating improved balance compared to the baseline. As the optimized clusters are mapped to BGAs, this balanced distribution reduces execution time variation across accumulators, improving overall resource utilization and reducing idle cycles during accumulation.

\subsection{Evaluation of DRAF} \label{subsec:DRAF}

\begin{figure}
    \centerline{\includegraphics[width=\columnwidth]{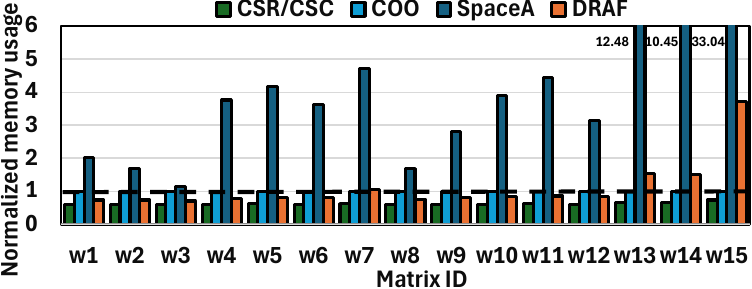}}
    \vskip -5pt
    \caption{Memory usage of CSR/CSC, SpaceA’s method, and DRAF normalized to the COO format}
    \label{Fig:DRAF result} 
\end{figure}

Fig.~\ref{Fig:DRAF result} compares the memory usage of the proposed DRAM row-aligned format (DRAF) with the conventional COO format and the row-mapping method proposed by SpaceA~\cite{SpaceA}. The workloads are presented in the same order as Table~\ref{tab:sparse_matrix_suite}. For DRAF, we account for the memory footprint of both sparse matrices and input vectors, including unused space within DRAM rows, while excluding only the storage reserved for partial-result buffers.

We also measure the memory usage of the conventional CSR/CSC formats. Because these formats store sparse matrices in a compact structure without row-aligned constraints, they achieve the smallest memory footprint among the evaluated formats, requiring approximately 0.60$\times$–0.73$\times$ the storage of COO across the evaluated workloads. While this compact representation minimizes storage overhead, it requires indirect indexing and irregular memory accesses during SpMV execution.

Compared to CSR/CSC, DRAF introduces additional storage overhead due to replicated column indices and zero padding required to align sparse data with DRAM row granularity. Across the evaluated workloads, DRAF increases memory usage by approximately 1.55$\times$ on average compared to CSR/CSC. This overhead primarily arises from explicitly embedding column indices and corresponding vector elements within each DRAM page, as well as padding when the number of non-zero elements per column does not fully utilize the SIMD width. Despite this moderate increase in storage, the row-aligned layout of DRAF enables regular memory accesses and eliminates indirect indexing during SpMV execution, making it more suitable for efficient PIM-based computation.

Across most workloads, DRAF reduces memory usage compared to COO, achieving an average reduction of 21.28\%. The largest reduction is observed in w3, where memory usage decreases by up to 29.82\%. However, in the case of w5, w7, w13, w14, and w15, DRAF incurs additional memory overhead. In particular, w15 exhibits up to a 3.7$\times$ increase compared to COO. This behavior arises when many columns contain fewer than 16 non-zero elements or when the number of non-zero elements per column is not a multiple of the SIMD width, resulting in underutilized DRAM row capacity.

Despite this overhead in certain cases, DRAF aligns sparse data with the access granularity required for computation, enabling efficient in-memory processing and tolerating limited storage inefficiency. In contrast, SpaceA’s row-mapping method assigns one sparse matrix row to a DRAM row, which can lead to severe internal fragmentation. Under the assumed configuration (1\,KB DRAM page, 2\,B data elements, and 4\,B row and column indices), this approach can waste nearly an entire DRAM row when a matrix row contains only a few non-zero elements.

As a result, SpaceA’s method increases memory usage by between 1.2$\times$ and 33.0$\times$ compared to COO, with workloads such as w5, w13, w14, and w15 exhibiting more than 10$\times$ overhead. Overall, DRAF reduces memory overhead by a geometric mean of 4.34$\times$ compared to SpaceA, demonstrating that DRAM-aware row-aligned compression is a practical and efficient approach for storing sparse matrices in PIM-based systems.

Beyond memory footprint reduction, DRAF also improves computational efficiency by restructuring sparse data to eliminate indirect accesses inherent in conventional formats such as COO. Although DRAF introduces limited data duplication by explicitly embedding column indices and corresponding vector elements within each DRAM page, and may incur zero padding when the number of non-zero elements per column does not fully utilize the column access granularity, this controlled redundancy enables direct, index-free access during outer-product execution. As a result, the processing units can consume operands directly from the row buffer without additional pointer chasing or scattered memory lookups. Therefore, compared to COO, DRAF not only achieves lower memory usage in most workloads but also transforms irregular, index-driven memory accesses into aligned and computation-friendly accesses, making it a highly efficient format for SpMV execution on HBM-based PIM architectures. Although CSR/CSC provides the most compact representation, its irregular access pattern limits its suitability for in-memory processing. DRAF, on the other hand, reorganizes sparse data to match DRAM row access granularity, enabling efficient PIM execution while maintaining reasonable storage efficiency.

\subsection{Hardware overhead}
We evaluate the hardware overhead of the additional logic introduced by \name using a synthesis-based methodology consistent with prior HBM-PIM studies. All logic components are synthesized using Synopsys Design Compiler with a SAED 14~nm FinFET standard-cell library. To approximate the DRAM peripheral logic process used in HBM-PIM implementations, we scale the synthesized area results from 14~nm to a 28~nm process using DeepScaleTool~\cite{deepscaletool}. We adopt a larger node than 20~nm because DRAM peripheral circuits are typically fabricated using more relaxed process technologies compared to logic-oriented standard-cell processes. Therefore, scaling to 28~nm provides a more conservative estimate that better reflects the characteristics of DRAM-based PIM implementations. 

Table~\ref{tab:area_breakdown} summarizes the measured area of each component. The bank-group accumulator (BGA) and the associated arbitrator together occupy 0.0854~mm$^2$ per instance. For comparison, the SIMD floating-point unit (FPU) and register files used for PIM computation occupy 0.1886~mm$^2$ and 0.2882~mm$^2$, respectively. Note that a single BGA is shared by four banks within a bank group (BG), unlike the SIMD FPU and register files, which are allocated per processing unit. These results indicate that the additional BGA logic introduces only a modest hardware overhead compared to the main compute data-path components of the PIM processing unit.

A global accumulator (GA) together with its on-die data buffer requires 0.845~mm$^2$ per instance. Since \name deploys one GA per pseudo-channel, a total of sixteen GA instances are integrated on the logic die, resulting in an aggregate GA area of 13.52~mm$^2$. Based on prior reports on HBM-PIM logic-die area~\cite{kwon202125, lee2021hardware, kim2021aquabolt}, the baseline processing unit (PU) occupies approximately 0.94~mm$^2$. Relative to this baseline, the BGA and arbitrator introduce only a 3.66\% additional area overhead. Furthermore, the sixteen GA instances and their data buffers collectively account for 11.35\% of the total logic-die area.

To further justify the physical feasibility of integrating the proposed logic-die accumulators, we compare the GA area with a floorplan-level HBM2 logic-die analysis reported in prior work~\cite{logic_die_unoccupied}. The prior work implements custom PIM unit clusters and a control unit inside the HBM2 logic die and shows that more than 48.52\% of the logic die can be occupied by PIM/control logic while still leaving approximately 46~mm$^2$ of unoccupied area after considering the TSV-centered floorplan and the physical separation of PIM unit clusters. Our area estimation shown in Table~\ref{tab:area_breakdown} reports that the sixteen GAs and on-die data buffers in \name require 13.52~mm$^2$ in total. This corresponds to only 29.4\% of the reported 46~mm$^2$ unoccupied-area budget, leaving 32.48~mm$^2$ of margin for routing resources, power-grid overhead, clock/control wiring, placement spacing, and floorplan inefficiency. The available free-area budget is 3.40$\times$ larger than the synthesized GA area. Even if the effective footprint increases by 2$\times$ or 3$\times$ due to floorplan-aware placement and routing around TSV/PHY-dominated regions, the resulting areas of 27.04~mm$^2$ and 40.56~mm$^2$ remain below the 46~mm$^2$ reference budget.

We also estimate the dynamic power overhead using the same synthesis flow without scale-up. To isolate the incremental cost beyond the baseline HBM-PIM processing unit, we synthesize only the newly introduced BGA components, including the index-queue pair, comparator, register read/write unit, adder controller, and flush controller. The synthesis results indicate that a single BGA consumes 31.85~$\mu\mathrm{W}$ of dynamic power. For comparison, a 16-lane FP16 SIMD multiplier synthesized under the same 14~nm library consumes 34.51~$\mu\mathrm{W}$, which is 8\% higher than the BGA. These results indicate that the additional accumulation logic introduces modest dynamic power overhead relative to existing PIM compute units. Considering the number of BGAs deployed per stack and previously reported HBM-PIM power envelopes, the proposed design operates within the thermal design power (TDP) constraints assumed for HBM-based PIM architectures.

We further evaluate the impact of increasing the index-queue depth from 16 entries to 32 entries. The synthesis results show that a 32-entry configuration increases the dynamic power consumption of a single BGA to 61.58~$\mu\mathrm{W}$, nearly doubling the power overhead. This level of consumption becomes comparable to, or exceeds, the power of baseline HBM-PIM compute units~\cite{kwon202125, kim2021aquabolt, lee2021hardware}, leading to a significantly higher aggregate stack-level power when multiple BGAs are instantiated. Increasing the queue depth reduces the frequency of queue flush events and increases the likelihood of successful intra-BGA accumulation, thereby decreasing the reduction burden on the GA. However, when measured across the evaluated workloads, the execution-time improvement remains marginal and does not provide a meaningful performance benefit relative to the substantial power increase. Considering the TDP constraints of HBM-based PIM systems, such a configuration would impose excessive thermal pressure on the logic die. Therefore, we adopt a 16-entry queue depth as a balanced design point that achieves sufficient accumulation capacity while maintaining power feasibility within the HBM stack.

\begin{table}[t]
\centering
\caption{Area overhead}
\label{tab:area_breakdown}
\small
\begin{tabular}{l c}
\hline
\textbf{Component} & \textbf{Area (mm$^2$)} \\
\hline
BGA + Arbitrator (per instance) & 0.0854 \\
SIMD FPU & 0.1886\\
Register files & 0.2882\\
\hline
GA + Data Buffer (per instance) & 0.845 \\
\hline
\end{tabular}
\end{table}

\section{Related Work}\label{sec:related_work}
\noindent\textbf{PIM architectures: }
Processing-in-memory has been widely studied as an architectural approach to mitigate the memory bandwidth and data movement bottlenecks observed in modern computing systems. Both industry and academia have actively explored PIM designs by augmenting existing memory technologies with near-data compute capabilities. Major memory vendors have demonstrated practical PIM solutions integrated into commodity memory devices. For instance, Samsung introduced HBM-based PIM architectures that embed SIMD-style processing units within 3D-stacked memory to exploit high internal bandwidth~\cite{kwon202125, lee2021hardware, kim2021aquabolt}. 

AiM proposes a PIM architecture implemented on GDDR6 memory, targeting bandwidth-intensive workloads through near-memory computation~\cite{he2020newton, lee20221ynm, kwon20221ynm, kwon2022system}. UPMEM presents a commercially deployed DRAM-based PIM platform that integrates lightweight processing cores directly inside memory chips~\cite{devaux2019true, ortega2024pim}. Beyond commercial systems, a large body of academic work has investigated PIM and near-data processing architectures based on 3D-stacked memory technologies~\cite{zhu2013accelerating, zhu20133d, zhang2014top, pugsley2014ndc, tesseract2015, ahn2015pim, farmahini2015nda, akin2015data, nai2017graphpim, zhang2018graphp, zhuo2019graphq, jin2023accelerating, tian2023abndp, kal2023aespa, yang2024recpim, rayn}. More recently, PIM architectures have also been explored as an enabling substrate for large-scale AI and data-intensive workloads~\cite{ortega2024pim, heo2024neupims, seo2024ianus, pimba}.

Recent studies have further demonstrated the feasibility of integrating substantial logic components within the logic die of 3D-stacked HBM memory systems. Prior work has presented PIM accelerators for inline data deduplication, graph processing, and quantized neural networks that incorporate compute logic inside stacked memory architectures, validating the practicality of logic-die integration~\cite{lee2019high, huang2020heterogeneous, lee2021quant, attacc, Duplex}. Moreover, DRAM vendors have discussed the possibility of adopting custom base-die logic in future HBM generations, indicating industrial support for incorporating programmable logic within stacked memory devices~\cite{kim2014hbm}.

\noindent\textbf{SpMV computations: }
Sparse matrix-vector multiplication (SpMV) is a fundamental kernel in a wide range of scientific and data analytics applications, yet its performance is often limited by irregular memory accesses and low arithmetic intensity. To alleviate these challenges, prior work has proposed various software-level optimizations to improve data locality, including tiling~\cite{li2020adaptive, chen2020tpspmv, niu2021tilespmv, namashivavam2021variable, fei2021regu2d, giannoula2022sparsep} and reordering techniques~\cite{fei2021regu2d}. These approaches aim to reduce memory traffic and improve cache utilization but remain constrained by the inherent irregularity of sparse data structures.

In parallel, researchers have developed specialized hardware accelerators designed to better tolerate irregular memory access patterns and unbalanced computations in SpMV workloads~\cite{pligouroudis2020modified, DRF, ReMCOO, kestur2012towards, umuroglu2014energy, fowers2014high, pal2018outerspace, hosseinabady2019streaming, sadi2019efficient, srivastava2020tensaurus, song2022serpens, kim2023multi, liu2023towards}. These architectures employ diverse techniques such as streaming dataflows, outer-product formulations, and customized memory hierarchies. However, efficiently managing partial results and memory traffic remains a key challenge, particularly for scalable SpMV execution.
\section{Conclusion}\label{sec:conclusion}
In this paper, we propose \name, an HBM-based PIM architecture that extends SparsePIM to more efficiently execute large-scale SpMV workloads. While SparsePIM improves SpMV execution by combining software-based column grouping, a DRAM-aware sparse compression format, and bank-group accumulators (BGAs), its accumulation scope is limited to intra-BG partial results. \name addresses this limitation by introducing global accumulators (GAs) and a lightweight arbitration mechanism that enables efficient inter-BG accumulation. By hierarchically reducing partial results—first within bank groups using BGAs and then across bank groups using the GA—\name significantly reduces redundant partial-result read/write operations and improves TSV bandwidth utilization. Furthermore, exporting accumulated results to an output buffer accessible by the host allows in-memory computation and host-side processing to overlap, mitigating the performance overhead caused by inter-BG synchronization. Our experimental results show that these architectural extensions consistently improve SpMV execution efficiency compared to SparsePIM. In particular, \name achieves an average speedup of 1.38$\times$ over SparsePIM and 6.16$\times$ over an RTX 3080 GPU baseline by reducing inter-BG partial results and increasing effective parallelism during hierarchical accumulation.

\bibliographystyle{unsrturl}
\bibliography{reference}

\begin{thebibliography}{100}

\bibitem{PCG}
E.F. Kaasschieter.
\newblock Preconditioned conjugate gradients for solving singular systems.
\newblock {\em Journal of Computational and Applied Mathematics}, 24(1):265--275, 1988.
\newblock URL: \url{https://www.sciencedirect.com/science/article/pii/0377042788903585}, \href {https://doi.org/10.1016/0377-0427(88)90358-5} {\path{doi:10.1016/0377-0427(88)90358-5}}.

\bibitem{CloudModeling}
Marat~F. Khairoutdinov and David~A. Randall.
\newblock A cloud resolving model as a cloud parameterization in the ncar community climate system model: Preliminary results.
\newblock {\em Geophysical Research Letters}, 28(18):3617--3620, 2001.
\newblock \href {https://doi.org/10.1029/2001GL013552} {\path{doi:10.1029/2001GL013552}}.

\bibitem{SCNN}
Baoyuan Liu, Min Wang, Hassan Foroosh, Marshall Tappen, and Marianna Pensky.
\newblock Sparse convolutional neural networks.
\newblock In {\em Proceedings of the IEEE Conference on Computer Vision and Pattern Recognition (CVPR)}, June 2015.

\bibitem{PageRank}
Sergey Brin and Lawrence Page.
\newblock The anatomy of a large-scale hypertextual web search engine.
\newblock {\em Computer Networks and ISDN Systems}, 30(1):107--117, 1998.
\newblock Proceedings of the Seventh International World Wide Web Conference.
\newblock URL: \url{https://www.sciencedirect.com/science/article/pii/S016975529800110X}, \href {https://doi.org/10.1016/S0169-7552(98)00110-X} {\path{doi:10.1016/S0169-7552(98)00110-X}}.

\bibitem{HITS}
Jon~M. Kleinberg.
\newblock Authoritative sources in a hyperlinked environment.
\newblock {\em J. ACM}, 46(5):604–632, September 1999.
\newblock \href {https://doi.org/10.1145/324133.324140} {\path{doi:10.1145/324133.324140}}.

\bibitem{RWR}
Hanghang Tong, Christos Faloutsos, and Jia-Yu Pan.
\newblock Random walk with restart: fast solutions and applications.
\newblock {\em Knowledge and Information Systems}, 14:327--346, 2008.
\newblock \href {https://doi.org/10.1007/s10115-007-0094-2} {\path{doi:10.1007/s10115-007-0094-2}}.

\bibitem{maringanti2009acceleration}
Anirudh Maringanti, Viraj Athavale, and Sachin~B. Patkar.
\newblock Acceleration of conjugate gradient method for circuit simulation using cuda.
\newblock In {\em 2009 International Conference on High Performance Computing (HiPC)}, pages 438--444, 2009.
\newblock \href {https://doi.org/10.1109/HIPC.2009.5433184} {\path{doi:10.1109/HIPC.2009.5433184}}.

\bibitem{circuit_simulation1}
Shih-Hung Weng, Quan Chen, Ngai Wong, and Chung-Kuan Cheng.
\newblock Circuit simulation via matrix exponential method for stiffness handling and parallel processing.
\newblock In {\em Proceedings of the International Conference on Computer-Aided Design}, ICCAD '12, page 407–414, New York, NY, USA, 2012. Association for Computing Machinery.
\newblock \href {https://doi.org/10.1145/2429384.2429469} {\path{doi:10.1145/2429384.2429469}}.

\bibitem{circuit_simulation2}
Shih-Hung Weng, Quan Chen, and Chung-Kuan Cheng.
\newblock Time-domain analysis of large-scale circuits by matrix exponential method with adaptive control.
\newblock {\em IEEE Transactions on Computer-Aided Design of Integrated Circuits and Systems}, 31(8):1180--1193, 2012.
\newblock \href {https://doi.org/10.1109/TCAD.2012.2189396} {\path{doi:10.1109/TCAD.2012.2189396}}.

\bibitem{kwon202125}
Young-Cheon Kwon, Suk~Han Lee, Jaehoon Lee, Sang-Hyuk Kwon, Je~Min Ryu, Jong-Pil Son, O~Seongil, Hak-Soo Yu, Haesuk Lee, Soo~Young Kim, Youngmin Cho, Jin~Guk Kim, Jongyoon Choi, Hyun-Sung Shin, Jin Kim, BengSeng Phuah, HyoungMin Kim, Myeong~Jun Song, Ahn Choi, Daeho Kim, SooYoung Kim, Eun-Bong Kim, David Wang, Shinhaeng Kang, Yuhwan Ro, Seungwoo Seo, JoonHo Song, Jaeyoun Youn, Kyomin Sohn, and Nam~Sung Kim.
\newblock 25.4 a 20nm 6gb function-in-memory dram, based on hbm2 with a 1.2tflops programmable computing unit using bank-level parallelism, for machine learning applications.
\newblock In {\em 2021 IEEE International Solid-State Circuits Conference (ISSCC)}, volume~64, pages 350--352, 2021.
\newblock \href {https://doi.org/10.1109/ISSCC42613.2021.9365862} {\path{doi:10.1109/ISSCC42613.2021.9365862}}.

\bibitem{lee2021hardware}
Sukhan Lee, Shin-haeng Kang, Jaehoon Lee, Hyeonsu Kim, Eojin Lee, Seungwoo Seo, Hosang Yoon, Seungwon Lee, Kyounghwan Lim, Hyunsung Shin, Jinhyun Kim, O~Seongil, Anand Iyer, David Wang, Kyomin Sohn, and Nam~Sung Kim.
\newblock Hardware architecture and software stack for pim based on commercial dram technology : Industrial product.
\newblock In {\em 2021 ACM/IEEE 48th Annual International Symposium on Computer Architecture (ISCA)}, pages 43--56, 2021.
\newblock \href {https://doi.org/10.1109/ISCA52012.2021.00013} {\path{doi:10.1109/ISCA52012.2021.00013}}.

\bibitem{kim2021aquabolt}
Jin~Hyun Kim, Shin-haeng Kang, Sukhan Lee, Hyeonsu Kim, Woongjae Song, Yuhwan Ro, Seungwon Lee, David Wang, Hyunsung Shin, Bengseng Phuah, Jihyun Choi, Jinin So, YeonGon Cho, JoonHo Song, Jangseok Choi, Jeonghyeon Cho, Kyomin Sohn, Youngsoo Sohn, Kwangil Park, and Nam~Sung Kim.
\newblock Aquabolt-xl: Samsung hbm2-pim with in-memory processing for ml accelerators and beyond.
\newblock In {\em 2021 IEEE Hot Chips 33 Symposium (HCS)}, pages 1--26, 2021.
\newblock \href {https://doi.org/10.1109/HCS52781.2021.9567191} {\path{doi:10.1109/HCS52781.2021.9567191}}.

\bibitem{kal2023aespa}
Hongju Kal, Chanyoung Yoo, and Won~Woo Ro.
\newblock Aespa: Asynchronous execution scheme to exploit bank-level parallelism of processing-in-memory.
\newblock In {\em Proceedings of the 56th Annual IEEE/ACM International Symposium on Microarchitecture}, MICRO '23, page 815–827, New York, NY, USA, 2023. Association for Computing Machinery.
\newblock \href {https://doi.org/10.1145/3613424.3614314} {\path{doi:10.1145/3613424.3614314}}.

\bibitem{baek2024psyncpim}
Daehyeon Baek, Soojin Hwang, and Jaehyuk Huh.
\newblock psyncpim: Partially synchronous execution of sparse matrix operations for all-bank pim architectures.
\newblock In {\em 2024 ACM/IEEE 51st Annual International Symposium on Computer Architecture (ISCA)}, pages 354--367, 2024.
\newblock \href {https://doi.org/10.1109/ISCA59077.2024.00034} {\path{doi:10.1109/ISCA59077.2024.00034}}.

\bibitem{SparsePIM}
Taewoon Kang, Geonwoo Choi, Taeweon Suh, and Gunjae Koo.
\newblock Sparsepim: An efficient hbm-based pim architecture for sparse matrix-vector multiplications.
\newblock In {\em Proceedings of the 39th ACM International Conference on Supercomputing}, ICS '25, page 495–512, New York, NY, USA, 2025. Association for Computing Machinery.
\newblock \href {https://doi.org/10.1145/3721145.3735111} {\path{doi:10.1145/3721145.3735111}}.

\bibitem{li2020dramsim3}
Shang Li, Zhiyuan Yang, Dhiraj Reddy, Ankur Srivastava, and Bruce Jacob.
\newblock Dramsim3: A cycle-accurate, thermal-capable dram simulator.
\newblock {\em IEEE Computer Architecture Letters}, 19(2):106--109, 2020.
\newblock \href {https://doi.org/10.1109/LCA.2020.2973991} {\path{doi:10.1109/LCA.2020.2973991}}.

\bibitem{saad2011numerical}
Yousef Saad.
\newblock {\em Numerical methods for large eigenvalue problems: revised edition}.
\newblock SIAM, 2011.

\bibitem{kourtis2008optimizing}
Kornilios Kourtis, Georgios Goumas, and Nectarios Koziris.
\newblock Optimizing sparse matrix-vector multiplication using index and value compression.
\newblock In {\em Proceedings of the 5th Conference on Computing Frontiers}, CF '08, page 87–96, New York, NY, USA, 2008. Association for Computing Machinery.
\newblock \href {https://doi.org/10.1145/1366230.1366244} {\path{doi:10.1145/1366230.1366244}}.

\bibitem{zhang2024near}
Chi Zhang, Paul Scheffler, Thomas Benz, Matteo Perotti, and Luca Benini.
\newblock Near-memory parallel indexing and coalescing: Enabling highly efficient indirect access for spmv.
\newblock In {\em 2024 Design, Automation \& Test in Europe Conference \& Exhibition (DATE)}, pages 1--6, 2024.
\newblock \href {https://doi.org/10.23919/DATE58400.2024.10546797} {\path{doi:10.23919/DATE58400.2024.10546797}}.

\bibitem{yesil2020speeding}
Serif Yesil, Azin Heidarshenas, Adam Morrison, and Josep Torrellas.
\newblock Speeding up spmv for power-law graph analytics by enhancing locality \& vectorization.
\newblock In {\em SC20: International Conference for High Performance Computing, Networking, Storage and Analysis}, pages 1--15, 2020.
\newblock \href {https://doi.org/10.1109/SC41405.2020.00090} {\path{doi:10.1109/SC41405.2020.00090}}.

\bibitem{CSPR2011}
B.~Neelima and Prakash~S. Raghavendra.
\newblock Cspr: Column only sparse matrix representation for performance improvement on gpu architecture.
\newblock In Dhinaharan Nagamalai, Eric Renault, and Murugan Dhanuskodi, editors, {\em Advances in Parallel Distributed Computing}, pages 581--595, Berlin, Heidelberg, 2011. Springer Berlin Heidelberg.

\bibitem{BRO_foramt}
Wai~Teng Tang, Wen~Jun Tan, Rick Siow~Mong Goh, Stephen~John Turner, and Weng-Fai Wong.
\newblock A family of bit-representation-optimized formats for fast sparse matrix-vector multiplication on the gpu.
\newblock {\em IEEE Transactions on Parallel and Distributed Systems}, 26(9):2373--2385, 2015.
\newblock \href {https://doi.org/10.1109/TPDS.2014.2357437} {\path{doi:10.1109/TPDS.2014.2357437}}.

\bibitem{ashari2015model}
Arash Ashari, Naser Sedaghati, John Eisenlohr, and P.~Sadayappan.
\newblock A model-driven blocking strategy for load balanced sparse matrix–vector multiplication on gpus.
\newblock {\em Journal of Parallel and Distributed Computing}, 76:3--15, 2015.
\newblock Special Issue on Architecture and Algorithms for Irregular Applications.
\newblock URL: \url{https://www.sciencedirect.com/science/article/pii/S0743731514002081}, \href {https://doi.org/10.1016/j.jpdc.2014.11.001} {\path{doi:10.1016/j.jpdc.2014.11.001}}.

\bibitem{maggioni2016optimization}
Marco Maggioni and Tanya Berger-Wolf.
\newblock Optimization techniques for sparse matrix–vector multiplication on gpus.
\newblock {\em Journal of Parallel and Distributed Computing}, 93-94:66--86, 2016.
\newblock URL: \url{https://www.sciencedirect.com/science/article/pii/S0743731516300028}, \href {https://doi.org/10.1016/j.jpdc.2016.03.011} {\path{doi:10.1016/j.jpdc.2016.03.011}}.

\bibitem{gao2021amf}
Jianhua Gao, Weixing Ji, Jie Liu, Senhao Shao, Yizhuo Wang, and Feng Shi.
\newblock Amf-csr: Adaptive multi-row folding of csr for spmv on gpu.
\newblock In {\em 2021 IEEE 27th International Conference on Parallel and Distributed Systems (ICPADS)}, pages 418--425, 2021.
\newblock \href {https://doi.org/10.1109/ICPADS53394.2021.00058} {\path{doi:10.1109/ICPADS53394.2021.00058}}.

\bibitem{DRF}
Shiqing Li, Di~Liu, and Weichen~LiuDi Liu.
\newblock Efficient fpga-based sparse matrix–vector multiplication with data reuse-aware compression.
\newblock {\em IEEE Transactions on Computer-Aided Design of Integrated Circuits and Systems}, 42(12):4606--4617, 2023.
\newblock \href {https://doi.org/10.1109/TCAD.2023.3281715} {\path{doi:10.1109/TCAD.2023.3281715}}.

\bibitem{malik2019sparse}
Sharad Malik and Pareesa~Ameneh Golnari.
\newblock Sparse matrix to matrix multiplication: A representation and architecture for acceleration.
\newblock In {\em 2019 IEEE 30th International Conference on Application-specific Systems, Architectures and Processors (ASAP)}, volume 2160-052X, pages 67--70, 2019.
\newblock \href {https://doi.org/10.1109/ASAP.2019.00-28} {\path{doi:10.1109/ASAP.2019.00-28}}.

\bibitem{pligouroudis2020modified}
Michail Pligouroudis, Rafael Angel~Gutierrez Nuno, and Tom Kazmierski.
\newblock Modified compressed sparse row format for accelerated fpga-based sparse matrix multiplication.
\newblock In {\em 2020 IEEE International Symposium on Circuits and Systems (ISCAS)}, pages 1--5, 2020.
\newblock \href {https://doi.org/10.1109/ISCAS45731.2020.9181266} {\path{doi:10.1109/ISCAS45731.2020.9181266}}.

\bibitem{ReMCOO}
Uditnarayan Mandal and Arighna Deb.
\newblock Remcoo: An efficient representation of sparse matrix-vector multiplication.
\newblock In {\em 2023 IEEE Guwahati Subsection Conference (GCON)}, pages 01--06, 2023.
\newblock \href {https://doi.org/10.1109/GCON58516.2023.10183488} {\path{doi:10.1109/GCON58516.2023.10183488}}.

\bibitem{chen2020tpspmv}
Yuedan Chen, Guoqing Xiao, Fan Wu, Zhuo Tang, and Keqin Li.
\newblock tpspmv: A two-phase large-scale sparse matrix-vector multiplication kernel for manycore architectures.
\newblock {\em Information Sciences}, 523:279--295, 2020.
\newblock URL: \url{https://www.sciencedirect.com/science/article/pii/S0020025520302024}, \href {https://doi.org/10.1016/j.ins.2020.03.020} {\path{doi:10.1016/j.ins.2020.03.020}}.

\bibitem{niu2021tilespmv}
Yuyao Niu, Zhengyang Lu, Meichen Dong, Zhou Jin, Weifeng Liu, and Guangming Tan.
\newblock Tilespmv: A tiled algorithm for sparse matrix-vector multiplication on gpus.
\newblock In {\em 2021 IEEE International Parallel and Distributed Processing Symposium (IPDPS)}, pages 68--78, 2021.
\newblock \href {https://doi.org/10.1109/IPDPS49936.2021.00016} {\path{doi:10.1109/IPDPS49936.2021.00016}}.

\bibitem{giannoula2022sparsep}
Christina Giannoula, Ivan Fernandez, Juan~G\'{o}mez Luna, Nectarios Koziris, Georgios Goumas, and Onur Mutlu.
\newblock Sparsep: Towards efficient sparse matrix vector multiplication on real processing-in-memory architectures.
\newblock {\em Proc. ACM Meas. Anal. Comput. Syst.}, 6(1), February 2022.
\newblock \href {https://doi.org/10.1145/3508041} {\path{doi:10.1145/3508041}}.

\bibitem{pal2018outerspace}
Subhankar Pal, Jonathan Beaumont, Dong-Hyeon Park, Aporva Amarnath, Siying Feng, Chaitali Chakrabarti, Hun-Seok Kim, David Blaauw, Trevor Mudge, and Ronald Dreslinski.
\newblock Outerspace: An outer product based sparse matrix multiplication accelerator.
\newblock In {\em 2018 IEEE International Symposium on High Performance Computer Architecture (HPCA)}, pages 724--736, 2018.
\newblock \href {https://doi.org/10.1109/HPCA.2018.00067} {\path{doi:10.1109/HPCA.2018.00067}}.

\bibitem{HBM_JEDEC}
{JEDEC Solid State Technology Association}.
\newblock {\em {JESD235A}: High Bandwidth Memory ({HBM}) {DRAM}}.
\newblock JEDEC, 2015.
\newblock JEDEC Standard.
\newblock URL: \url{https://www.jedec.org/standards-documents/docs/jesd235a}.

\bibitem{HBM2_JEDEC}
{JEDEC Solid State Technology Association}.
\newblock {\em {JESD235D}: High Bandwidth Memory ({HBM}) {DRAM}}.
\newblock JEDEC, 2021.
\newblock JEDEC Standard.
\newblock URL: \url{https://www.jedec.org/standards-documents/docs/jesd238}.

\bibitem{jun2017hbm}
Hongshin Jun, Jinhee Cho, Kangseol Lee, Ho-Young Son, Kwiwook Kim, Hanho Jin, and Keith Kim.
\newblock Hbm (high bandwidth memory) dram technology and architecture.
\newblock In {\em 2017 IEEE International Memory Workshop (IMW)}, pages 1--4, 2017.
\newblock \href {https://doi.org/10.1109/IMW.2017.7939084} {\path{doi:10.1109/IMW.2017.7939084}}.

\bibitem{lee201425}
Dong~Uk Lee, Kyung~Whan Kim, Kwan~Weon Kim, Hongjung Kim, Ju~Young Kim, Young~Jun Park, Jae~Hwan Kim, Dae~Suk Kim, Heat~Bit Park, Jin~Wook Shin, Jang~Hwan Cho, Ki~Hun Kwon, Min~Jeong Kim, Jaejin Lee, Kun~Woo Park, Byongtae Chung, and Sungjoo Hong.
\newblock 25.2 a 1.2v 8gb 8-channel 128gb/s high-bandwidth memory (hbm) stacked dram with effective microbump i/o test methods using 29nm process and tsv.
\newblock In {\em 2014 IEEE International Solid-State Circuits Conference Digest of Technical Papers (ISSCC)}, pages 432--433, 2014.
\newblock \href {https://doi.org/10.1109/ISSCC.2014.6757501} {\path{doi:10.1109/ISSCC.2014.6757501}}.

\bibitem{lee201618}
Jong~Chern Lee, Jihwan Kim, Kyung~Whan Kim, Young~Jun Ku, Dae~Suk Kim, Chunseok Jeong, Tae~Sik Yun, Hongjung Kim, Ho~Sung Cho, Yeon~Ok Kim, Jae~Hwan Kim, Jin~Ho Kim, Sangmuk Oh, Hyun~Sung Lee, Ki~Hun Kwon, Dong~Beom Lee, Young~Jae Choi, Jeajin Lee, Hyeon~Gon Kim, Jun~Hyun Chun, Jonghoon Oh, and Seok~Hee Lee.
\newblock 18.3 a 1.2v 64gb 8-channel 256gb/s hbm dram with peripheral-base-die architecture and small-swing technique on heavy load interface.
\newblock In {\em 2016 IEEE International Solid-State Circuits Conference (ISSCC)}, pages 318--319, 2016.
\newblock \href {https://doi.org/10.1109/ISSCC.2016.7418035} {\path{doi:10.1109/ISSCC.2016.7418035}}.

\bibitem{cho20181}
Jin~Hee Cho, Jihwan Kim, Woo~Young Lee, Dong~Uk Lee, Tae~Kyun Kim, Heat~Bit Park, Chunseok Jeong, Myeong-Jae Park, Seung~Geun Baek, Seokwoo Choi, Byung~Kuk Yoon, Young~Jae Choi, Kyo~Yun Lee, Daeyong Shim, Jonghoon Oh, Jinkook Kim, and Seok-Hee Lee.
\newblock A 1.2v 64gb 341gb/s hbm2 stacked dram with spiral point-to-point tsv structure and improved bank group data control.
\newblock In {\em 2018 IEEE International Solid-State Circuits Conference - (ISSCC)}, pages 208--210, 2018.
\newblock \href {https://doi.org/10.1109/ISSCC.2018.8310257} {\path{doi:10.1109/ISSCC.2018.8310257}}.

\bibitem{lee202022}
Dong~Uk Lee, Ho~Sung Cho, Jihwan Kim, Young~Jun Ku, Sangmuk Oh, Chul Dae~Kim, Hyun~Woo Kim, Woo~Young Lee, Tae~Kyun Kim, Tae~Sik Yun, Min~Jeong Kim, SeungGyeon Lim, Seong~Hee Lee, Byung~Kuk Yun, Jun~Il Moon, Ji~Hwan Park, Seokwoo Choi, Young~Jun Park, Chang~Kwon Lee, Chunseok Jeong, Jae-Seung Lee, Sang~Hun Lee, Woo~Sung We, Jong~Chan Yun, Doobock Lee, Junghyun Shin, Seungchan Kim, Junghwan Lee, Jiho Choi, Yucheon Ju, Myeong-Jae Park, Kang~Seol Lee, Youngdo Hur, Daeyong Shim, Sangkwon Lee, Junhyun Chun, and Kyo-Won Jin.
\newblock 22.3 a 128gb 8-high 512gb/s hbm2e dram with a pseudo quarter bank structure, power dispersion and an instruction-based at-speed pmbist.
\newblock In {\em 2020 IEEE International Solid-State Circuits Conference - (ISSCC)}, pages 334--336, 2020.
\newblock \href {https://doi.org/10.1109/ISSCC19947.2020.9062977} {\path{doi:10.1109/ISSCC19947.2020.9062977}}.

\bibitem{park2022192}
Myeong-Jae Park, Jinhyung Lee, Kyungjun Cho, Jihwan Park, Junil Moon, Sung-Hak Lee, Tae-Kyun Kim, Sanghoon Oh, Seokwoo Choi, Yongsuk Choi, Ho~Sung Cho, Taesik Yun, Young~Jun Koo, Jae-Seung Lee, Byung-Kuk Yoon, Young-Jun Park, Sangmuk Oh, Chang~Kwon Lee, Seong-Hee Lee, Hyun-Woo Kim, Yucheon Ju, Seung-Kyun Lim, Kyo~Yun Lee, Sang-Hoon Lee, Woo~Sung We, Seungchan Kim, Seung~Min Yang, Keonho Lee, In-Keun Kim, Younghyun Jeon, Jae-Hyung Park, Jong~Chan Yun, Seonyeol Kim, Dong-Yeol Lee, Su-Hyun Oh, Jung-Hyun Shin, Yeonho Lee, Jieun Jang, and Joohwan Cho.
\newblock A 192-gb 12-high 896-gb/s hbm3 dram with a tsv auto-calibration scheme and machine-learning-based layout optimization.
\newblock {\em IEEE Journal of Solid-State Circuits}, 58(1):256--269, 2023.
\newblock \href {https://doi.org/10.1109/JSSC.2022.3193354} {\path{doi:10.1109/JSSC.2022.3193354}}.

\bibitem{lee202413}
Jinhyung Lee, Kyungjun Cho, Chang~Kwon Lee, Yeonho Lee, Jae-Hyung Park, Su-Hyun Oh, Yucheon Ju, Chunseok Jeong, Ho~Sung Cho, Jaeseung Lee, Tae-Sik Yun, Jin~Hee Cho, Sangmuk Oh, Junil Moon, Young-Jun Park, Hong-Seok Choi, In-Keun Kim, Seung~Min Yang, Sun-Yeol Kim, Jaemin Jang, Jinwook Kim, Seong-Hee Lee, Younghyun Jeon, Juhyung Park, Tae-Kyun Kim, Dongyoon Ka, Sanghoon Oh, Jinse Kim, Junyeol Jeon, Seonhong Kim, Kyeong~Tae Kim, Taeho Kim, Hyeonjin Yang, Dongju Yang, Minseop Lee, Heewoong Song, Dongwook Jang, Junghyun Shin, Hyunsik Kim, Changki Baek, Hajun Jeong, Jongchan Yoon, Seung-Kyun Lim, Kyo~Yun Lee, Young~Jun Koo, Myeong-Jae Park, Joohwan Cho, and Jonghwan Kim.
\newblock 13.4 a 48gb 16-high 1280gb/s hbm3e dram with all-around power tsv and a 6-phase rdqs scheme for tsv area optimization.
\newblock In {\em 2024 IEEE International Solid-State Circuits Conference (ISSCC)}, volume~67, pages 238--240, 2024.
\newblock \href {https://doi.org/10.1109/ISSCC49657.2024.10454440} {\path{doi:10.1109/ISSCC49657.2024.10454440}}.

\bibitem{sohn201618}
Kyomin Sohn, Won-Joo Yun, Reum Oh, Chi-Sung Oh, Seong-Young Seo, Min-Sang Park, Dong-Hak Shin, Won-Chang Jung, Sang-Hoon Shin, Je-Min Ryu, Hye-Seung Yu, Jae-Hun Jung, Hyunui Lee, Seok-Yong Kang, Young-Soo Sohn, Jung-Hwan Choi, Yong-Cheol Bae, Seong-Jin Jang, and Gyoyoung Jin.
\newblock A 1.2 v 20 nm 307 gb/s hbm dram with at-speed wafer-level io test scheme and adaptive refresh considering temperature distribution.
\newblock {\em IEEE J. Solid-State Circuits}, 52(1):250--260, 2017.
\newblock \href {https://doi.org/10.1109/JSSC.2016.2602221} {\path{doi:10.1109/JSSC.2016.2602221}}.

\bibitem{oh202022}
Chi-Sung Oh, Ki~Chul Chun, Young-Yong Byun, Yong-Ki Kim, So-Young Kim, Yesin Ryu, Jaewon Park, Sinho Kim, Sanguhn Cha, Donghak Shin, Jungyu Lee, Jong-Pil Son, Byung-Kyu Ho, Seong-Jin Cho, Beomyong Kil, Sungoh Ahn, Baekmin Lim, Yongsik Park, Kijun Lee, Myung-Kyu Lee, Seungduk Baek, Junyong Noh, Jae-Wook Lee, Seungseob Lee, Sooyoung Kim, Botak Lim, Seouk-Kyu Choi, Jin-Guk Kim, Hye-In Choi, Hyuk-Jun Kwon, Jun~Jin Kong, Kyomin Sohn, Nam~Sung Kim, Kwang-Il Park, and Jung-Bae Lee.
\newblock 22.1 a 1.1v 16gb 640gb/s hbm2e dram with a data-bus window-extension technique and a synergetic on-die ecc scheme.
\newblock In {\em 2020 IEEE International Solid-State Circuits Conference - (ISSCC)}, pages 330--332, 2020.
\newblock \href {https://doi.org/10.1109/ISSCC19947.2020.9063110} {\path{doi:10.1109/ISSCC19947.2020.9063110}}.

\bibitem{chae20234nm}
Kwanyeob Chae, Jaegeun Song, Yoonjae Choi, Jiyeon Park, Billy Koo, Jihun Oh, Shinyoung Yi, Won Lee, Dongha Kim, Kyeongkeun Kang, Eunsu Kim, Juyoung Kim, Sanghune Park, Sungcheol Park, Mijung Noh, Hyo~Gyuem Rhew, and Jongshin Shin.
\newblock A 4-nm 1.15 tb/s hbm3 interface with resistor-tuned offset calibration and in situ margin detection.
\newblock {\em IEEE Journal of Solid-State Circuits}, 59(1):231--242, 2024.
\newblock \href {https://doi.org/10.1109/JSSC.2023.3330485} {\path{doi:10.1109/JSSC.2023.3330485}}.

\bibitem{5746413}
Jung-Sik Kim, Chi~Sung Oh, Hocheol Lee, Donghyuk Lee, Hyong-Ryol Hwang, Sooman Hwang, Byongwook Na, Joungwook Moon, Jin-Guk Kim, Hanna Park, Jang-Woo Ryu, Kiwon Park, Sang-Kyu Kang, So-Young Kim, Hoyoung Kim, Jong-Min Bang, Hyunyoon Cho, Minsoo Jang, Cheolmin Han, Jung-Bae Lee, Kyehyun Kyung, Joo-Sun Choi, and Young-Hyun Jun.
\newblock A 1.2v 12.8gb/s 2gb mobile wide-i/o dram with 4×128 i/os using tsv-based stacking.
\newblock In {\em 2011 IEEE International Solid-State Circuits Conference}, pages 496--498, 2011.
\newblock \href {https://doi.org/10.1109/ISSCC.2011.5746413} {\path{doi:10.1109/ISSCC.2011.5746413}}.

\bibitem{SpaceA}
Xinfeng Xie, Zheng Liang, Peng Gu, Abanti Basak, Lei Deng, Ling Liang, Xing Hu, and Yuan Xie.
\newblock Spacea: Sparse matrix vector multiplication on processing-in-memory accelerator.
\newblock In {\em 2021 IEEE International Symposium on High-Performance Computer Architecture (HPCA)}, pages 570--583, 2021.
\newblock \href {https://doi.org/10.1109/HPCA51647.2021.00055} {\path{doi:10.1109/HPCA51647.2021.00055}}.

\bibitem{kang2024spdram}
Jieui Kang, Soeun Choi, Eunjin Lee, and Jaehyeong Sim.
\newblock Spdram: Efficient in-dram acceleration of sparse matrix-vector multiplication.
\newblock {\em IEEE Access}, 12:176009--176021, 2024.
\newblock \href {https://doi.org/10.1109/ACCESS.2024.3505622} {\path{doi:10.1109/ACCESS.2024.3505622}}.

\bibitem{seshadri2017ambit}
Vivek Seshadri, Donghyuk Lee, Thomas Mullins, Hasan Hassan, Amirali Boroumand, Jeremie Kim, Michael~A. Kozuch, Onur Mutlu, Phillip~B. Gibbons, and Todd~C. Mowry.
\newblock Ambit: in-memory accelerator for bulk bitwise operations using commodity dram technology.
\newblock In {\em Proceedings of the 50th Annual IEEE/ACM International Symposium on Microarchitecture}, MICRO-50 '17, page 273–287, New York, NY, USA, 2017. Association for Computing Machinery.
\newblock \href {https://doi.org/10.1145/3123939.3124544} {\path{doi:10.1145/3123939.3124544}}.

\bibitem{koo_iiswc15}
Gunjae Koo, Hyeran Jeon, and Murali Annavaram.
\newblock Revealing critical loads and hidden data locality in gpgpu applications.
\newblock In {\em 2015 IEEE International Symposium on Workload Characterization}, pages 120--129, 2015.
\newblock \href {https://doi.org/10.1109/IISWC.2015.23} {\path{doi:10.1109/IISWC.2015.23}}.

\bibitem{SMASH}
Konstantinos Kanellopoulos, Nandita Vijaykumar, Christina Giannoula, Roknoddin Azizi, Skanda Koppula, Nika~Mansouri Ghiasi, Taha Shahroodi, Juan~Gomez Luna, and Onur Mutlu.
\newblock Smash: Co-designing software compression and hardware-accelerated indexing for efficient sparse matrix operations.
\newblock In {\em Proceedings of the 52nd Annual IEEE/ACM International Symposium on Microarchitecture}, MICRO '52, page 600–614, New York, NY, USA, 2019. Association for Computing Machinery.
\newblock \href {https://doi.org/10.1145/3352460.3358286} {\path{doi:10.1145/3352460.3358286}}.

\bibitem{INJE_ACCESS}
Inje Kim, Jonghyun Jeong, Yunho Oh, Myung~Kuk Yoon, and Gunjae Koo.
\newblock Analyzing gcn aggregation on gpu.
\newblock {\em IEEE Access}, 10:113046--113060, 2022.
\newblock \href {https://doi.org/10.1109/ACCESS.2022.3217222} {\path{doi:10.1109/ACCESS.2022.3217222}}.

\bibitem{POWER-LAW}
Yong-Yeon Jo, Myung-Hwan Jang, Sang-Wook Kim, and Sunju Park.
\newblock Realgraph: A graph engine leveraging the power-law distribution of real-world graphs.
\newblock In {\em The World Wide Web Conference}, WWW '19, page 807–817, New York, NY, USA, 2019. Association for Computing Machinery.
\newblock \href {https://doi.org/10.1145/3308558.3313434} {\path{doi:10.1145/3308558.3313434}}.

\bibitem{Kmeans}
Kristina~P. Sinaga and Miin-Shen Yang.
\newblock Unsupervised k-means clustering algorithm.
\newblock {\em IEEE Access}, 8:80716--80727, 2020.
\newblock \href {https://doi.org/10.1109/ACCESS.2020.2988796} {\path{doi:10.1109/ACCESS.2020.2988796}}.

\bibitem{rodriguez2019clustering}
Mayra~Z. Rodriguez, Cesar~H. Comin, Dalcimar Casanova, Odemir~M. Bruno, Diego~R. Amancio, Luciano da~F. Costa, and Francisco~A. Rodrigues.
\newblock Clustering algorithms: A comparative approach.
\newblock {\em PLOS ONE}, 14(1):1--34, 01 2019.
\newblock \href {https://doi.org/10.1371/journal.pone.0210236} {\path{doi:10.1371/journal.pone.0210236}}.

\bibitem{wang2020efficiency}
Sheng Wang, Yuan Sun, and Zhifeng Bao.
\newblock On the efficiency of k-means clustering: evaluation, optimization, and algorithm selection.
\newblock {\em Proceedings of the VLDB Endowment}, 14(2):163–175, October 2020.
\newblock \href {https://doi.org/10.14778/3425879.3425887} {\path{doi:10.14778/3425879.3425887}}.

\bibitem{jain2010data}
Anil~K. Jain.
\newblock Data clustering: 50 years beyond k-means.
\newblock {\em Pattern Recognition Letters}, 31(8):651--666, 2010.
\newblock Award winning papers from the 19th International Conference on Pattern Recognition (ICPR).
\newblock URL: \url{https://www.sciencedirect.com/science/article/pii/S0167865509002323}, \href {https://doi.org/10.1016/j.patrec.2009.09.011} {\path{doi:10.1016/j.patrec.2009.09.011}}.

\bibitem{hegde2019extensor}
Kartik Hegde, Hadi Asghari-Moghaddam, Michael Pellauer, Neal Crago, Aamer Jaleel, Edgar Solomonik, Joel Emer, and Christopher~W. Fletcher.
\newblock Extensor: An accelerator for sparse tensor algebra.
\newblock In {\em Proceedings of the 52nd Annual IEEE/ACM International Symposium on Microarchitecture}, MICRO '52, page 319–333, New York, NY, USA, 2019. Association for Computing Machinery.
\newblock \href {https://doi.org/10.1145/3352460.3358275} {\path{doi:10.1145/3352460.3358275}}.

\bibitem{sadi2019efficient}
Fazle Sadi, Joe Sweeney, Tze~Meng Low, James~C. Hoe, Larry Pileggi, and Franz Franchetti.
\newblock Efficient spmv operation for large and highly sparse matrices using scalable multi-way merge parallelization.
\newblock In {\em Proceedings of the 52nd Annual IEEE/ACM International Symposium on Microarchitecture}, MICRO '52, page 347–358, New York, NY, USA, 2019. Association for Computing Machinery.
\newblock \href {https://doi.org/10.1145/3352460.3358330} {\path{doi:10.1145/3352460.3358330}}.

\bibitem{usui2016cost}
Takuma Usui, Thiem Van~Chu, and Kenji Kise.
\newblock A cost-effective and scalable merge sorter tree on fpgas.
\newblock In {\em 2016 Fourth International Symposium on Computing and Networking (CANDAR)}, pages 47--56, 2016.
\newblock \href {https://doi.org/10.1109/CANDAR.2016.0023} {\path{doi:10.1109/CANDAR.2016.0023}}.

\bibitem{mashimo2017cost}
Susumu Mashimo, Thiem Van~Chu, and Kenji Kise.
\newblock Cost-effective and high-throughput merge network: Architecture for the fastest fpga sorting accelerator.
\newblock {\em SIGARCH Comput. Archit. News}, 44(4):8–13, January 2017.
\newblock \href {https://doi.org/10.1145/3039902.3039905} {\path{doi:10.1145/3039902.3039905}}.

\bibitem{cusparse}
CUDA Nvidia.
\newblock Cusparse library.
\newblock {\em NVIDIA Corporation, Santa Clara, California}, 2025.

\bibitem{dram_process}
Jaewon Park, Jae~Hoon Lee, Sang-Kil Park, Ki~Chul Chun, Kyomin Sohn, and Sungho Kang.
\newblock An in-dram bist for 16 gb ddr4 dram in the 2nd 10-nm-class dram process.
\newblock {\em IEEE Access}, 9:33487--33497, 2021.
\newblock \href {https://doi.org/10.1109/ACCESS.2021.3061349} {\path{doi:10.1109/ACCESS.2021.3061349}}.

\bibitem{tang2021pitch}
Yanzhe Tang, Zhongming Liu, Weibing Shang, Fengqin Zhang, Bernard Wu, Zhong Kong, Hongwen Li, Hong Ma, and Kanyu Cao.
\newblock Pitch device design in 10nm-class dram process through dtco.
\newblock In {\em 2021 IEEE 14th International Conference on ASIC (ASICON)}, pages 1--4, 2021.
\newblock \href {https://doi.org/10.1109/ASICON52560.2021.9620445} {\path{doi:10.1109/ASICON52560.2021.9620445}}.

\bibitem{deepscaletool}
Satyabrata Sarangi and Bevan Baas.
\newblock Deepscaletool: A tool for the accurate estimation of technology scaling in the deep-submicron era.
\newblock In {\em 2021 IEEE International Symposium on Circuits and Systems (ISCAS)}, pages 1--5, 2021.
\newblock \href {https://doi.org/10.1109/ISCAS51556.2021.9401196} {\path{doi:10.1109/ISCAS51556.2021.9401196}}.

\bibitem{logic_die_unoccupied}
Seongguk Kim, Subin Kim, Kyungjun Cho, Taein Shin, Hyunwook Park, Daehwan Lho, Shinyoung Park, Kyungjune Son, Gapyeol Park, Seungtaek Jeong, Youngwoo Kim, and Joungho Kim.
\newblock Signal integrity and computing performance analysis of a processing-in-memory of high bandwidth memory (pim-hbm) scheme.
\newblock {\em IEEE Transactions on Components, Packaging and Manufacturing Technology}, 11(11):1955--1970, 2021.
\newblock \href {https://doi.org/10.1109/TCPMT.2021.3117071} {\path{doi:10.1109/TCPMT.2021.3117071}}.

\bibitem{he2020newton}
Mingxuan He, Choungki Song, Ilkon Kim, Chunseok Jeong, Seho Kim, Il~Park, Mithuna Thottethodi, and T.~N. Vijaykumar.
\newblock Newton: A dram-maker’s accelerator-in-memory (aim) architecture for machine learning.
\newblock In {\em 2020 53rd Annual IEEE/ACM International Symposium on Microarchitecture (MICRO)}, pages 372--385, 2020.
\newblock \href {https://doi.org/10.1109/MICRO50266.2020.00040} {\path{doi:10.1109/MICRO50266.2020.00040}}.

\bibitem{lee20221ynm}
Seongju Lee, Kyuyoung Kim, Sanghoon Oh, Joonhong Park, Gimoon Hong, Dongyoon Ka, Kyudong Hwang, Jeongje Park, Kyeongpil Kang, Jungyeon Kim, Junyeol Jeon, Nahsung Kim, Yongkee Kwon, Kornijcuk Vladimir, Woojae Shin, Jongsoon Won, Minkyu Lee, Hyunha Joo, Haerang Choi, Jaewook Lee, Donguc Ko, Younggun Jun, Keewon Cho, Ilwoong Kim, Choungki Song, Chunseok Jeong, Daehan Kwon, Jieun Jang, Il~Park, Junhyun Chun, and Joohwan Cho.
\newblock A 1ynm 1.25v 8gb, 16gb/s/pin gddr6-based accelerator-in-memory supporting 1tflops mac operation and various activation functions for deep-learning applications.
\newblock In {\em 2022 IEEE International Solid-State Circuits Conference (ISSCC)}, volume~65, pages 1--3, 2022.
\newblock \href {https://doi.org/10.1109/ISSCC42614.2022.9731711} {\path{doi:10.1109/ISSCC42614.2022.9731711}}.

\bibitem{kwon20221ynm}
Daehan Kwon, Seongju Lee, Kyuyoung Kim, Sanghoon Oh, Joonhong Park, Gi-Moon Hong, Dongyoon Ka, Kyudong Hwang, Jeongje Park, Kyeongpil Kang, Jungyeon Kim, Junyeol Jeon, Nahsung Kim, Yongkee Kwon, Vladimir Kornijcuk, Woojae Shin, Jongsoon Won, Minkyu Lee, Hyunha Joo, Haerang Choi, Guhyun Kim, Byeongju An, Jaewook Lee, Donguc Ko, Younggun Jun, Ilwoong Kim, Choungki Song, Ilkon Kim, Chanwook Park, Seho Kim, Chunseok Jeong, Euicheol Lim, Dongkyun Kim, Jieun Jang, Il~Park, Junhyun Chun, and Joohwan Cho.
\newblock A 1ynm 1.25v 8gb 16gb/s/pin gddr6-based accelerator-in-memory supporting 1tflops mac operation and various activation functions for deep learning application.
\newblock {\em IEEE Journal of Solid-State Circuits}, 58(1):291--302, 2023.
\newblock \href {https://doi.org/10.1109/JSSC.2022.3200718} {\path{doi:10.1109/JSSC.2022.3200718}}.

\bibitem{kwon2022system}
Yongkee Kwon, Kornijcuk Vladimir, Nahsung Kim, Woojae Shin, Jongsoon Won, Minkyu Lee, Hyunha Joo, Haerang Choi, Guhyun Kim, Byeongju An, Jeongbin Kim, Jaewook Lee, Ilkon Kim, Jaehan Park, Chanwook Park, Yosub Song, Byeongsu Yang, Hyungdeok Lee, Seho Kim, Daehan Kwon, Seongju Lee, Kyuyoung Kim, Sanghoon Oh, Joonhong Park, Gimoon Hong, Dongyoon Ka, Kyudong Hwang, Jeongje Park, Kyeongpil Kang, Jungyeon Kim, Junyeol Jeon, Myeongjun Lee, Minyoung Shin, Minhwan Shin, Jaekyung Cha, Changson Jung, Kijoon Chang, Chunseok Jeong, Euicheol Lim, Il~Park, Junhyun Chun, and Sk~Hynix.
\newblock System architecture and software stack for gddr6-aim.
\newblock In {\em 2022 IEEE Hot Chips 34 Symposium (HCS)}, pages 1--25, 2022.
\newblock \href {https://doi.org/10.1109/HCS55958.2022.9895629} {\path{doi:10.1109/HCS55958.2022.9895629}}.

\bibitem{devaux2019true}
Fabrice Devaux.
\newblock { The true Processing In Memory accelerator }.
\newblock In {\em 2019 IEEE Hot Chips 31 Symposium (HCS)}, pages 1--24, Los Alamitos, CA, USA, August 2019. IEEE Computer Society.
\newblock URL: \url{https://doi.ieeecomputersociety.org/10.1109/HOTCHIPS.2019.8875680}, \href {https://doi.org/10.1109/HOTCHIPS.2019.8875680} {\path{doi:10.1109/HOTCHIPS.2019.8875680}}.

\bibitem{ortega2024pim}
Cristobal Ortega, Yann Falevoz, and Renaud Ayrignac.
\newblock Pim-ai: A novel architecture for high-efficiency llm inference, 2024.
\newblock URL: \url{https://arxiv.org/abs/2411.17309}, \href {https://arxiv.org/abs/2411.17309} {\path{arXiv:2411.17309}}.

\bibitem{zhu2013accelerating}
Qiuling Zhu, Tobias Graf, H.~Ekin Sumbul, Larry Pileggi, and Franz Franchetti.
\newblock Accelerating sparse matrix-matrix multiplication with 3d-stacked logic-in-memory hardware.
\newblock In {\em 2013 IEEE High Performance Extreme Computing Conference (HPEC)}, pages 1--6, 2013.
\newblock \href {https://doi.org/10.1109/HPEC.2013.6670336} {\path{doi:10.1109/HPEC.2013.6670336}}.

\bibitem{zhu20133d}
Qiuling Zhu, Berkin Akin, H.~Ekin Sumbul, Fazle Sadi, James~C. Hoe, Larry Pileggi, and Franz Franchetti.
\newblock A 3d-stacked logic-in-memory accelerator for application-specific data intensive computing.
\newblock In {\em 2013 IEEE International 3D Systems Integration Conference (3DIC)}, pages 1--7, 2013.
\newblock \href {https://doi.org/10.1109/3DIC.2013.6702348} {\path{doi:10.1109/3DIC.2013.6702348}}.

\bibitem{zhang2014top}
Dongping Zhang, Nuwan Jayasena, Alexander Lyashevsky, Joseph~L. Greathouse, Lifan Xu, and Michael Ignatowski.
\newblock Top-pim: throughput-oriented programmable processing in memory.
\newblock In {\em Proceedings of the 23rd International Symposium on High-Performance Parallel and Distributed Computing}, HPDC '14, page 85–98, New York, NY, USA, 2014. Association for Computing Machinery.
\newblock \href {https://doi.org/10.1145/2600212.2600213} {\path{doi:10.1145/2600212.2600213}}.

\bibitem{pugsley2014ndc}
Seth~H Pugsley, Jeffrey Jestes, Huihui Zhang, Rajeev Balasubramonian, Vijayalakshmi Srinivasan, Alper Buyuktosunoglu, Al~Davis, and Feifei Li.
\newblock Ndc: Analyzing the impact of 3d-stacked memory+logic devices on mapreduce workloads.
\newblock In {\em 2014 IEEE International Symposium on Performance Analysis of Systems and Software (ISPASS)}, pages 190--200, 2014.
\newblock \href {https://doi.org/10.1109/ISPASS.2014.6844483} {\path{doi:10.1109/ISPASS.2014.6844483}}.

\bibitem{tesseract2015}
Junwhan Ahn, Sungpack Hong, Sungjoo Yoo, Onur Mutlu, and Kiyoung Choi.
\newblock A scalable processing-in-memory accelerator for parallel graph processing.
\newblock In {\em Proceedings of the 42nd Annual International Symposium on Computer Architecture}, ISCA '15, page 105–117, New York, NY, USA, 2015. Association for Computing Machinery.
\newblock \href {https://doi.org/10.1145/2749469.2750386} {\path{doi:10.1145/2749469.2750386}}.

\bibitem{ahn2015pim}
Junwhan Ahn, Sungjoo Yoo, Onur Mutlu, and Kiyoung Choi.
\newblock Pim-enabled instructions: a low-overhead, locality-aware processing-in-memory architecture.
\newblock In {\em Proceedings of the 42nd Annual International Symposium on Computer Architecture}, ISCA '15, page 336–348, New York, NY, USA, 2015. Association for Computing Machinery.
\newblock \href {https://doi.org/10.1145/2749469.2750385} {\path{doi:10.1145/2749469.2750385}}.

\bibitem{farmahini2015nda}
Amin Farmahini-Farahani, Jung~Ho Ahn, Katherine Morrow, and Nam~Sung Kim.
\newblock Nda: Near-dram acceleration architecture leveraging commodity dram devices and standard memory modules.
\newblock In {\em 2015 IEEE 21st International Symposium on High Performance Computer Architecture (HPCA)}, pages 283--295, 2015.
\newblock \href {https://doi.org/10.1109/HPCA.2015.7056040} {\path{doi:10.1109/HPCA.2015.7056040}}.

\bibitem{akin2015data}
Berkin Akin, Franz Franchetti, and James~C. Hoe.
\newblock Data reorganization in memory using 3d-stacked dram.
\newblock In {\em Proceedings of the 42nd Annual International Symposium on Computer Architecture}, ISCA '15, page 131–143, New York, NY, USA, 2015. Association for Computing Machinery.
\newblock \href {https://doi.org/10.1145/2749469.2750397} {\path{doi:10.1145/2749469.2750397}}.

\bibitem{nai2017graphpim}
Lifeng Nai, Ramyad Hadidi, Jaewoong Sim, Hyojong Kim, Pranith Kumar, and Hyesoon Kim.
\newblock Graphpim: Enabling instruction-level pim offloading in graph computing frameworks.
\newblock In {\em 2017 IEEE International Symposium on High Performance Computer Architecture (HPCA)}, pages 457--468, 2017.
\newblock \href {https://doi.org/10.1109/HPCA.2017.54} {\path{doi:10.1109/HPCA.2017.54}}.

\bibitem{zhang2018graphp}
Mingxing Zhang, Youwei Zhuo, Chao Wang, Mingyu Gao, Yongwei Wu, Kang Chen, Christos Kozyrakis, and Xuehai Qian.
\newblock Graphp: Reducing communication for pim-based graph processing with efficient data partition.
\newblock In {\em 2018 IEEE International Symposium on High Performance Computer Architecture (HPCA)}, pages 544--557, 2018.
\newblock \href {https://doi.org/10.1109/HPCA.2018.00053} {\path{doi:10.1109/HPCA.2018.00053}}.

\bibitem{zhuo2019graphq}
Youwei Zhuo, Chao Wang, Mingxing Zhang, Rui Wang, Dimin Niu, Yanzhi Wang, and Xuehai Qian.
\newblock Graphq: Scalable pim-based graph processing.
\newblock In {\em Proceedings of the 52nd Annual IEEE/ACM International Symposium on Microarchitecture}, MICRO '52, page 712–725, New York, NY, USA, 2019. Association for Computing Machinery.
\newblock \href {https://doi.org/10.1145/3352460.3358256} {\path{doi:10.1145/3352460.3358256}}.

\bibitem{jin2023accelerating}
Hai Jin, Dan Chen, Long Zheng, Yu~Huang, Pengcheng Yao, Jin Zhao, Xiaofei Liao, and Wenbin Jiang.
\newblock Accelerating graph convolutional networks through a pim-accelerated approach.
\newblock {\em IEEE Transactions on Computers}, 72(9):2628--2640, 2023.
\newblock \href {https://doi.org/10.1109/TC.2023.3257514} {\path{doi:10.1109/TC.2023.3257514}}.

\bibitem{tian2023abndp}
Boyu Tian, Qihang Chen, and Mingyu Gao.
\newblock Abndp: Co-optimizing data access and load balance in near-data processing.
\newblock In {\em Proceedings of the 28th ACM International Conference on Architectural Support for Programming Languages and Operating Systems, Volume 3}, ASPLOS 2023, page 3–17, New York, NY, USA, 2023. Association for Computing Machinery.
\newblock \href {https://doi.org/10.1145/3582016.3582026} {\path{doi:10.1145/3582016.3582026}}.

\bibitem{yang2024recpim}
Weidong Yang, Yuqing Yang, Shuya Ji, Jianfei Jiang, Naifeng Jing, Qin Wang, Zhigang Mao, and Weiguang Sheng.
\newblock Recpim: Efficient in-memory processing for personalized recommendation inference using near-bank architecture.
\newblock {\em IEEE Transactions on Computer-Aided Design of Integrated Circuits and Systems}, 43(10):2854--2867, 2024.
\newblock \href {https://doi.org/10.1109/TCAD.2024.3386117} {\path{doi:10.1109/TCAD.2024.3386117}}.

\bibitem{rayn}
Mohammadreza Saed, Prashant~J. Nair, and Tor~M. Aamodt.
\newblock Rayn: Ray tracing acceleration with near-memory computing.
\newblock In {\em Proceedings of the 58th IEEE/ACM International Symposium on Microarchitecture}, MICRO '25, page 277–291, New York, NY, USA, 2025. Association for Computing Machinery.
\newblock \href {https://doi.org/10.1145/3725843.3756067} {\path{doi:10.1145/3725843.3756067}}.

\bibitem{heo2024neupims}
Guseul Heo, Sangyeop Lee, Jaehong Cho, Hyunmin Choi, Sanghyeon Lee, Hyungkyu Ham, Gwangsun Kim, Divya Mahajan, and Jongse Park.
\newblock Neupims: Npu-pim heterogeneous acceleration for batched llm inferencing.
\newblock In {\em Proceedings of the 29th ACM International Conference on Architectural Support for Programming Languages and Operating Systems, Volume 3}, ASPLOS '24, page 722–737, New York, NY, USA, 2024. Association for Computing Machinery.
\newblock \href {https://doi.org/10.1145/3620666.3651380} {\path{doi:10.1145/3620666.3651380}}.

\bibitem{seo2024ianus}
Minseok Seo, Xuan~Truong Nguyen, Seok~Joong Hwang, Yongkee Kwon, Guhyun Kim, Chanwook Park, Ilkon Kim, Jaehan Park, Jeongbin Kim, Woojae Shin, Jongsoon Won, Haerang Choi, Kyuyoung Kim, Daehan Kwon, Chunseok Jeong, Sangheon Lee, Yongseok Choi, Wooseok Byun, Seungcheol Baek, Hyuk-Jae Lee, and John Kim.
\newblock Ianus: Integrated accelerator based on npu-pim unified memory system.
\newblock In {\em Proceedings of the 29th ACM International Conference on Architectural Support for Programming Languages and Operating Systems, Volume 3}, ASPLOS '24, page 545–560, New York, NY, USA, 2024. Association for Computing Machinery.
\newblock \href {https://doi.org/10.1145/3620666.3651324} {\path{doi:10.1145/3620666.3651324}}.

\bibitem{pimba}
Wonung Kim, Yubin Lee, Yoonsung Kim, Jinwoo Hwang, Seongryong Oh, Jiyong Jung, Aziz Huseynov, Woong~Gyu Park, Chang~Hyun Park, Divya Mahajan, and Jongse Park.
\newblock Pimba: A processing-in-memory acceleration for post-transformer large language model serving.
\newblock In {\em Proceedings of the 58th IEEE/ACM International Symposium on Microarchitecture}, MICRO '25, page 292–307, New York, NY, USA, 2025. Association for Computing Machinery.
\newblock \href {https://doi.org/10.1145/3725843.3756121} {\path{doi:10.1145/3725843.3756121}}.

\bibitem{lee2019high}
Young~Seo Lee, Kyung~Min Kim, Ji~Heon Lee, Jeong~Hwan Choi, and Sung~Woo Chung.
\newblock A high-performance processing-in-memory accelerator for inline data deduplication.
\newblock In {\em 2019 IEEE 37th International Conference on Computer Design (ICCD)}, pages 515--523, 2019.
\newblock \href {https://doi.org/10.1109/ICCD46524.2019.00077} {\path{doi:10.1109/ICCD46524.2019.00077}}.

\bibitem{huang2020heterogeneous}
Yu~Huang, Long Zheng, Pengcheng Yao, Jieshan Zhao, Xiaofei Liao, Hai Jin, and Jingling Xue.
\newblock A heterogeneous pim hardware-software co-design for energy-efficient graph processing.
\newblock In {\em 2020 IEEE International Parallel and Distributed Processing Symposium (IPDPS)}, pages 684--695, 2020.
\newblock \href {https://doi.org/10.1109/IPDPS47924.2020.00076} {\path{doi:10.1109/IPDPS47924.2020.00076}}.

\bibitem{lee2021quant}
Young~Seo Lee, Eui-Young Chung, Young-Ho Gong, and Sung~Woo Chung.
\newblock Quant-pim: An energy-efficient processing-in-memory accelerator for layerwise quantized neural networks.
\newblock {\em IEEE Embedded Systems Letters}, 13(4):162--165, 2021.
\newblock \href {https://doi.org/10.1109/LES.2021.3050253} {\path{doi:10.1109/LES.2021.3050253}}.

\bibitem{attacc}
Jaehyun Park, Jaewan Choi, Kwanhee Kyung, Michael~Jaemin Kim, Yongsuk Kwon, Nam~Sung Kim, and Jung~Ho Ahn.
\newblock Attacc! unleashing the power of pim for batched transformer-based generative model inference.
\newblock In {\em Proceedings of the 29th ACM International Conference on Architectural Support for Programming Languages and Operating Systems, Volume 2}, ASPLOS '24, page 103–119, New York, NY, USA, 2024. Association for Computing Machinery.
\newblock \href {https://doi.org/10.1145/3620665.3640422} {\path{doi:10.1145/3620665.3640422}}.

\bibitem{Duplex}
Sungmin Yun, Kwanhee Kyung, Juhwan Cho, Jaewan Choi, Jongmin Kim, Byeongho Kim, Sukhan Lee, Kyomin Sohn, and Jung~Ho Ahn.
\newblock Duplex: A device for large language models with mixture of experts, grouped query attention, and continuous batching.
\newblock In {\em 2024 57th IEEE/ACM International Symposium on Microarchitecture (MICRO)}, pages 1429--1443, 2024.
\newblock \href {https://doi.org/10.1109/MICRO61859.2024.00105} {\path{doi:10.1109/MICRO61859.2024.00105}}.

\bibitem{kim2014hbm}
Joonyoung Kim and Younsu Kim.
\newblock Hbm: Memory solution for bandwidth-hungry processors.
\newblock In {\em 2014 IEEE Hot Chips 26 Symposium (HCS)}, pages 1--24, 2014.
\newblock \href {https://doi.org/10.1109/HOTCHIPS.2014.7478812} {\path{doi:10.1109/HOTCHIPS.2014.7478812}}.

\bibitem{li2020adaptive}
Min Li, Yulong Ao, and Chao Yang.
\newblock Adaptive spmv/spmspv on gpus for input vectors of varied sparsity.
\newblock {\em IEEE Transactions on Parallel and Distributed Systems}, 32(7):1842--1853, 2021.
\newblock \href {https://doi.org/10.1109/TPDS.2020.3040150} {\path{doi:10.1109/TPDS.2020.3040150}}.

\bibitem{namashivavam2021variable}
Naveen Namashivavam, Sanyam Mehta, and Pen-Chung Yew.
\newblock Variable-sized blocks for locality-aware spmv.
\newblock In {\em 2021 IEEE/ACM International Symposium on Code Generation and Optimization (CGO)}, pages 211--221, 2021.
\newblock \href {https://doi.org/10.1109/CGO51591.2021.9370327} {\path{doi:10.1109/CGO51591.2021.9370327}}.

\bibitem{fei2021regu2d}
Xiang Fei and Youhui Zhang.
\newblock Regu2d: Accelerating vectorization of spmv on intel processors through 2d-partitioning and regular arrangement.
\newblock In {\em Proceedings of the 50th International Conference on Parallel Processing}, ICPP '21, New York, NY, USA, 2021. Association for Computing Machinery.
\newblock \href {https://doi.org/10.1145/3472456.3472479} {\path{doi:10.1145/3472456.3472479}}.

\bibitem{kestur2012towards}
Srinidhi Kestur, John~D. Davis, and Eric~S. Chung.
\newblock Towards a universal fpga matrix-vector multiplication architecture.
\newblock In {\em 2012 IEEE 20th International Symposium on Field-Programmable Custom Computing Machines}, pages 9--16, 2012.
\newblock \href {https://doi.org/10.1109/FCCM.2012.12} {\path{doi:10.1109/FCCM.2012.12}}.

\bibitem{umuroglu2014energy}
Yaman Umuroglu and Magnus Jahre.
\newblock An energy efficient column-major backend for fpga spmv accelerators.
\newblock In {\em 2014 IEEE 32nd International Conference on Computer Design (ICCD)}, pages 432--439, 2014.
\newblock \href {https://doi.org/10.1109/ICCD.2014.6974716} {\path{doi:10.1109/ICCD.2014.6974716}}.

\bibitem{fowers2014high}
Jeremy Fowers, Kalin Ovtcharov, Karin Strauss, Eric~S. Chung, and Greg Stitt.
\newblock A high memory bandwidth fpga accelerator for sparse matrix-vector multiplication.
\newblock In {\em 2014 IEEE 22nd Annual International Symposium on Field-Programmable Custom Computing Machines}, pages 36--43, 2014.
\newblock \href {https://doi.org/10.1109/FCCM.2014.23} {\path{doi:10.1109/FCCM.2014.23}}.

\bibitem{hosseinabady2019streaming}
Mohammad Hosseinabady and Jose~Luis Nunez-Yanez.
\newblock A streaming dataflow engine for sparse matrix-vector multiplication using high-level synthesis.
\newblock {\em IEEE Transactions on Computer-Aided Design of Integrated Circuits and Systems}, 39(6):1272--1285, 2020.
\newblock \href {https://doi.org/10.1109/TCAD.2019.2912923} {\path{doi:10.1109/TCAD.2019.2912923}}.

\bibitem{srivastava2020tensaurus}
Nitish Srivastava, Hanchen Jin, Shaden Smith, Hongbo Rong, David Albonesi, and Zhiru Zhang.
\newblock Tensaurus: A versatile accelerator for mixed sparse-dense tensor computations.
\newblock In {\em 2020 IEEE International Symposium on High Performance Computer Architecture (HPCA)}, pages 689--702, 2020.
\newblock \href {https://doi.org/10.1109/HPCA47549.2020.00062} {\path{doi:10.1109/HPCA47549.2020.00062}}.

\bibitem{song2022serpens}
Linghao Song, Yuze Chi, Licheng Guo, and Jason Cong.
\newblock Serpens: a high bandwidth memory based accelerator for general-purpose sparse matrix-vector multiplication.
\newblock In {\em Proceedings of the 59th ACM/IEEE Design Automation Conference}, DAC '22, page 211–216, New York, NY, USA, 2022. Association for Computing Machinery.
\newblock \href {https://doi.org/10.1145/3489517.3530420} {\path{doi:10.1145/3489517.3530420}}.

\bibitem{kim2023multi}
Whijin Kim, Hana Kim, Jihye Lee, Hyunji Kim, and Ji-Hoon Kim.
\newblock Multi-mode spmv accelerator for transprecision pagerank with real-world graphs.
\newblock {\em IEEE Access}, 11:6261--6272, 2023.
\newblock \href {https://doi.org/10.1109/ACCESS.2023.3237079} {\path{doi:10.1109/ACCESS.2023.3237079}}.

\bibitem{liu2023towards}
Bowen Liu and Dajiang Liu.
\newblock Towards high-bandwidth-utilization spmv on fpgas via partial vector duplication.
\newblock In {\em Proceedings of the 28th Asia and South Pacific Design Automation Conference}, ASPDAC '23, page 33–38, New York, NY, USA, 2023. Association for Computing Machinery.
\newblock \href {https://doi.org/10.1145/3566097.3567839} {\path{doi:10.1145/3566097.3567839}}.

\end{thebibliography}

\end{document}